\documentclass[11pt,a4paper]{amsart}
\usepackage[hmargin=22mm,vmargin=22mm]{geometry}
\usepackage{amssymb}
\newcommand{\dd}{\mathrm d}
\newcommand{\al}{\boldsymbol\alpha}
\newcommand{\sig}{\boldsymbol\sigma}
\newcommand{\R}{\mathbb R}
\newcommand{\kk}{\kappa_{\rm c}}
\newcommand{\tr}{\operatorname{tr}}
\newcommand{\one}{\mathbf1}
\newcommand{\re}{\operatorname{Re}}
\newcommand{\sphavg}[1]{\left\langle #1\right\rangle_v}
\newcommand{\br}[2]{\langle #1,#2\rangle}
\newcommand{\HS}{\mathrm{HS}}
\newtheorem{theorem}{Theorem}
\newtheorem{lemma}[theorem]{Lemma}
\newtheorem{proposition}[theorem]{Proposition}
\newtheorem{corollary}[theorem]{Corollary}
\newcommand{\Ran}{\operatorname{Ran}}
\newcommand{\sgn}{\operatorname{sgn}}
\newcommand{\crit}{\mathrm{crit}}
\newcommand{\rem}{\mathrm{rem}}
\newcommand{\bmat}{\mathsf R}
\newcommand{\bnext}{\widetilde{\mathsf R}}
\newcommand{\vmat}{\mathsf V}
\newcommand{\vhat}{\widehat{\mathsf V}}
\numberwithin{equation}{section}
\allowdisplaybreaks[1]
\begin{document}
\title[Critical coupling and binding energies in the magnetic Brown--Ravenhall model]{Critical Coulomb coupling and binding energy sums\\
in the magnetic Brown--Ravenhall model}
\author{Rafael Benguria}
\address{Instituto de F\'isica\\
  Pontificia Universidad Cat\'olica de Chile\\
  Av.~Vicu\~na Mackenna 4860\\ Macul\\ 7820436, Santiago\\ Chile}
\email{rbenguri@uc.cl}
\author{Heinz Siedentop}
\address{Mathematisches Institut\\ Ludwig-Maximilians-Universit\"at
  M\"unchen\\ Theresienstra\ss e 39\\ 80333 M\"unchen\\ and Munich
  Center for Quantum Science and Technology (MCQST)\\
  Schellingstr. 4\\ 80799 M\"unchen\\ Germany}
\email{h.s@lmu.de}
\date{21 December 2026}
\thanks{HS thanks the Institute of Physics of the Pontificia
Universidad Cat\'olica de Chile for its hospitality.
HS was supported in part by the Deutsche Forschungsgemeinschaft
(DFG) under EXC~2111 (project no.~390814868) and TRR~352
(project no.~470903074). RB was supported in part by FONDECYT
(Chile), project no.~1241863.
The authors used OpenAI's ChatGPT and Google's Gemini for mathematical
discussions, for developing and checking arguments, and for assistance
in preparing the manuscript. They also used ChatGPT to develop the
verification program. The authors take full responsibility for the
text, proofs and computations.}
\begin{abstract}
We consider an atom of nuclear charge $Z$ with $N$ electrons of mass
$m\ge0$ in the no-pair model of Lieb, Siedentop and Solovej.
The self-generated magnetic field enters the Dirac operator defining
the electronic subspace. Let $\alpha$ denote the fine-structure constant.
For $0<\alpha\le1/135$, the total energy, including the field energy,
is bounded below over all states and fields of finite energy if and
only if $\alpha Z\le2/(\pi/2+2/\pi)$, the field-free Brown--Ravenhall
threshold. At equality we obtain the lower bound $-40.6\,mc^2$ including
rest energy, where $c$ is the speed of light.
For divergence-free vector fields on $\mathbb R^3$ we improve the sharp
scalar Sobolev constant for the $L^6$ norm by a factor $2^{-1/6}$.
Throughout the stable range, for $m>0$ and bounded $N/Z$, the sum
of the $N$ largest hydrogenic binding energies, after subtracting the
field energy and taking the supremum over fields, differs from the
field-free Schr\"odinger sum by $O(mc^2(\alpha Z)^4)$.
\end{abstract}
\maketitle

\section{The atom and its critical coupling}
Can a magnetic field generated by the electrons lower the critical
nuclear charge of a relativistic atom? The field changes both the
kinetic energy and the subspace of states describing electrons.
Near the nucleus, where the Coulomb attraction and the relativistic
kinetic energy have the same scaling, even a small change in their
relative size could lead to collapse. We show that for the physical
value of the fine-structure constant the energy required to produce
the field prevents collapse all the way to the critical charge of
the field-free atom.

The Brown--Ravenhall model \cite{BR} uses the positive spectral
projection of the free Dirac operator. Its critical Coulomb coupling
$\kk$ was determined in \cite{EPS}. We use the term \emph{magnetic
Brown--Ravenhall model} for the no-pair model of Lieb, Siedentop
and Solovej \cite{LSS}, in which the vector potential enters the
projection as well as the kinetic energy. Their stability theorem
for matter assumes, among other conditions, $\alpha Z<2/\pi$.
For a fixed locally bounded vector potential which is Lipschitz near
the nucleus, Matte and Stockmeyer \cite[Theorem 2.1]{MS} proved
semiboundedness at $\kk$. For a quantized radiation field with an
ultraviolet cutoff see K\"onenberg, Matte and Stockmeyer
\cite[Proposition 2.3]{KMS}.

Allowing the electrons to generate the field requires a lower bound
uniform in the number of electrons with an explicit coefficient of
the squared field norm. Here the Coulomb gauge is important.
Theorem~\ref{sob} improves the scalar Sobolev constant by the factor
$2^{-1/6}$ for divergence-free fields. With the other estimates fixed,
this increases the range of our proof from $\alpha\le1/165$ to
$\alpha\le1/135$. The factor itself is not sharp, as the proof in
Appendix~\ref{sobsec} shows.

\subsection*{The model}
We use units in which $\hbar=c=1$, retain the rest energy and
absorb the charge into the vector potential as in \cite{LSS}.
We write
\begin{equation}
 p=-\mathrm{i}\nabla,\qquad |p|=\sqrt{-\Delta},\qquad V(x)=|x|^{-1},\qquad
 \kk=\frac{2}{\pi/2+2/\pi}.
\end{equation}
The real vector potential $A\in L^6(\R^3,\R^3)$ has $\nabla A\in L^2$
and $\operatorname{div}A=0$, so that the magnetic field
$B=\nabla\times A$ satisfies $\|B\|_2=\|\nabla A\|_2$. For a fixed
mass $m\ge0$ the Dirac operator on $L^2(\R^3,\mathbb C^4)$ and its
positive spectral projection are
\begin{equation}\label{dirac}
 D_A=\al\cdot(p+A)+m\beta,\qquad
 \Lambda_A=\one_{(0,\infty)}(D_A).
\end{equation}
Here $\al$ and $\beta$ are the Dirac matrices in the standard
representation. The open interval in \eqref{dirac} excludes zero modes.
We use $H^s$ for the Sobolev space of order $s$ with two or four
components as appropriate, and take scalar products linear in the
second argument. Traces of unbounded operators are understood as
form traces. In particular, $\tr(|D_A|-\kk V)\gamma$ denotes
$\tr(|D_A|^{1/2}\gamma |D_A|^{1/2})-\kk\tr(V^{1/2}\gamma V^{1/2})$.

\begin{theorem}\label{main}
Let $0\le\gamma\le\Lambda_A$, $\tr\gamma<\infty$ and
$\tr |D_A|\gamma<\infty$. Then
\begin{equation}\label{result}
 \boxed{\displaystyle
 \tr(|D_A|-\kk V)\gamma\ge-40.6\,m-c_B\|B\|_2^2,\qquad
 c_B=\frac{11.60}{1.47^2}<5.3682 .}
\end{equation}
\end{theorem}

Since $8\pi c_B<135$, the field energy $\|B\|_2^2/(8\pi\alpha)$
covers the entire magnetic contribution whenever $\alpha\le1/135$.
In particular, at zero mass no negative term remains.

Consider a normalized antisymmetric state $\Psi\in\bigwedge^N\Ran\Lambda_A$
in the form domain of $\sum_i |D_A|_i$. Its one-particle density
matrix $\gamma$ has trace $N$ and satisfies the hypotheses of
Theorem~\ref{main} by the exclusion principle. Writing $E_{\rm ee}$
for the expectation of $\sum_{i<j}|x_i-x_j|^{-1}$ in $\Psi$ and
$\kappa=\alpha Z$, we have the total energy
\begin{equation}
 \mathcal E=\tr(|D_A|-\kappa V)\gamma+\alpha E_{\rm ee}
                    +\frac{\|B\|_2^2}{8\pi\alpha}.
\end{equation}

\begin{corollary}\label{atom}
For every $N\ge1$ and $0<\alpha\le1/135$ the infimum of $\mathcal E$
over $\Psi$ and $A$ is finite for $0\le\kappa\le\kk$ and equals
$-\infty$ for $\kappa>\kk$. More precisely, for $0\le\kappa\le\kk$,
\begin{equation}\label{reserve}
 \mathcal E\ge\left(1-\frac{\kappa}{\kk}\right)\tr |D_A|\gamma+\alpha E_{\rm ee}
 +\left(\frac1{8\pi\alpha}-\frac{\kappa}{\kk}c_B\right)\|B\|_2^2
 -40.6\,m\,\frac{\kappa}{\kk} .
\end{equation}
For $m=0$ the infimum in this range is zero.
\end{corollary}
\begin{proof}
Writing $|D_A|-\kappa V$ as the convex combination of $|D_A|$ and
$|D_A|-\kk V$ with respective weights $1-\kappa/\kk$ and $\kappa/\kk$
gives \eqref{reserve} by Theorem~\ref{main}. At $\alpha=1/137$
the coefficient of $\|B\|_2^2$ still exceeds $0.082$ at critical coupling.
For $m=0$ the lower bound zero is approached by taking $A=0$
and dilating an admissible state to arbitrarily large distances.
The free massless projection commutes with dilations and every term
in the energy tends to zero.

For the converse it suffices to take $A=0$. If $\kappa>\kk$,
the one-electron energy for $m>0$ is unbounded below by
\cite[Theorem~1]{EPS}. For $m=0$, Theorem~2 of \cite{BSS} gives
a negative trial energy. Since the free massless projection
commutes with dilations, shrinking the orbital towards the nucleus
makes its energy arbitrarily negative.

For each fixed orbital of such a sequence, we adjoin $N-1$
translates of positive free Schwartz orbitals with momentum supports
away from zero. As the translation vectors and their mutual distances
tend to infinity, the Gram matrix tends to the identity and the
mutual Coulomb energies tend to zero. The latter follows first for
Schwartz functions and then by approximation in $H^{1/2}$ using
$|x-y|^{-1}\le(\pi/2)|p_x|$. Orthonormalization changes the energy
by $o(1)$ for the fixed orbital. Choosing the distances separately
for each member of the sequence therefore adds only a bounded
energy to the Slater determinant.
\end{proof}

\subsection*{Finite sums of binding energies}
Whereas the total energy includes the rest energy, we measure each
binding energy from the bottom $m$ of the positive continuum.
We compare the two theories for the same measurable attraction
$0\le U\le\kappa V$, $0\le\kappa\le\kk$. In particular, the potential
may describe a nucleus partly screened by the other electrons.

For $m>0$ and $N\ge1$ put
\begin{align}
 S_N(A,U)&=\sup_{\substack{0\le\gamma\le\Lambda_A\\ \tr\gamma\le N}}
                  \tr(m+U-|D_A|)\gamma ,\label{sumD}\\
 S_N^{\rm S}(U)&=\sup_{\substack{0\le\omega\le1\\\tr\omega\le N}}
                  \tr\big(U-p^2/(2m)\big)\omega .\label{sumS}
\end{align}
In \eqref{sumD} the potential acts as $\Lambda_A U\Lambda_A$ on
four-spinors, whereas in \eqref{sumS} it acts by multiplication on
two-spinors. Since at critical coupling we do not know whether a
minimizer in a larger form domain has finite kinetic energy, we
take both suprema over test density matrices of finite kinetic energy.
The trace inequalities allow for fewer than $N$ bound states.

The same convex combination as in Corollary~\ref{atom}, together
with $|D_A|\ge m$, gives the explicit bound
\begin{equation}\label{roughsum}
 S_N(A,U)\le\frac{\kappa}{\kk}\big(mN+40.6\,m+c_B\|B\|_2^2\big).
\end{equation}
At critical coupling this allows the full rest energy for each
additional electron, whereas for a Coulomb potential the
Schr\"odinger sum grows only as $N^{1/3}$. To recover that dependence
we estimate the difference between the sums.

For radial $U$ in the absence of a field, Frank, Siedentop and
Warzel \cite[Theorem 3.1]{FSW} obtained a bound of order $\kappa^4$
on the spectral shift, with summable decay in angular momentum.
Our comparison requires no symmetry of $U$. We keep the coefficient
$\zeta$ of the field energy free. The term $c_B\|B\|_2^2$ covers
the magnetic loss in \eqref{roughsum}. Requiring a further
$\varepsilon N$ serves only to bound $\|B\|_2$ independently of $N$
for trials that can improve the supremum. For
$\zeta=1/(8\pi\alpha)$ and $\alpha\le1/135$, the existence of a
uniform $\varepsilon>0$ is equivalent to boundedness of $\alpha N$,
since $1-8\pi\alpha c_B$ is bounded away from zero.

Throughout this paper, $C$ denotes a positive constant that may
change from one occurrence to the next. Without a subscript, $C$
is independent of all parameters. With a subscript, it
may depend only on the parameters indicated. Explicitly defined
quantities such as $C_a$ in Section~\ref{principal} retain their
stated meaning.

\begin{theorem}[Binding energy sums]\label{sums}
Let $m>0$, $N\ge1$, $0\le\kappa\le\kk$ and $0\le U\le\kappa V$.
For $\varepsilon>0$ and $\zeta\ge c_B+\varepsilon N$,
\begin{align}
 S_N^{\rm S}(U)-Cm\kappa^4
 &\le S_N(0,U)\le\sup_A\big\{S_N(A,U)-\zeta\|B\|_2^2\big\}
 \notag\\
 &\le S_N^{\rm S}(U)+C_\varepsilon m
        \left(\kappa^4+\frac{\kappa^3 N^{2/3}}{\zeta}\right).\label{comparison}
\end{align}
In particular,
\begin{equation}\label{freeS}
 \big|S_N(0,U)-S_N^{\rm S}(U)\big|\le C m\kappa^4.
\end{equation}
\end{theorem}

Since $N^{2/3}/\zeta\le\varepsilon^{-1}N^{-1/3}$, the error remains
bounded as more shells are filled. To obtain \eqref{freeS} we fix
$\varepsilon=1$ and let $\zeta$ tend to infinity in the upper bound
for $S_N(0,U)$, keeping the field-free trial fixed.

\begin{corollary}\label{hydrogen}
Under the hypotheses on $m,N,\kappa,U$ of Theorem~\ref{sums}, let
$0<\alpha\le1/135$ and $\alpha N\le K<\infty$. We can take
$\vartheta=0.9995$ throughout this range and $\vartheta=0.99$ if
$\alpha\le1/137$. For every $A$,
\begin{equation}\label{use}
 S_N(A,U)-\vartheta\,\frac{\|B\|_2^2}{8\pi\alpha}
 \le S_N^{\rm S}(U)+C_K m(\kappa^4+\alpha\kappa^3N^{2/3})
 \le S_N^{\rm S}(U)+C'_K m\kappa^2 .
\end{equation}
If $\kappa=\alpha Z$ and $N/Z$ stays bounded, the error is
$O(m\kappa^4)$ with a constant depending only on the bound for $N/Z$.
For a point nucleus under the same hypotheses, let $n\ge0$
be the largest integer for which
the first $n$ shells contain at most $N$ electrons, that is,
$M_n=2\sum_{k=1}^n k^2\le N$. In this case
\begin{equation}\label{finite}
 \sup_A\left\{S_N(A,\kappa V)-\frac{\|B\|_2^2}{8\pi\alpha}\right\}
 =m\kappa^2\left(n+\frac{N-M_n}{2(n+1)^2}\right)+O(m\kappa^4).
\end{equation}
\end{corollary}
\begin{proof}
The choice of $\vartheta$ leaves
$\vartheta-8\pi\alpha c_B>10^{-4}$ in both cases by \eqref{n:sums}.
Thus $\zeta=\vartheta/(8\pi\alpha)$ satisfies Theorem~\ref{sums}
with $\varepsilon=10^{-4}/(8\pi K)$, which gives \eqref{use} since
$\alpha N^{2/3}\le K$ and $\kappa\le1$.
For $\kappa=\alpha Z$ we have $\alpha N=\kappa N/Z\le\kk N/Z$
and $\alpha N^{2/3}=\kappa(N/Z)N^{-1/3}$. Hence a bound on $N/Z$
alone suffices and the error has the fourth power of $\kappa$.
Taking $A=0$ gives the lower bound by \eqref{freeS}. The $k$th
Schr\"odinger shell has $2k^2$ states, each with binding energy
$m\kappa^2/(2k^2)$. Summing their contributions, including those
of the partly filled shell, proves \eqref{finite}.
\end{proof}

Since $M_n=n(n+1)(2n+1)/3$, the leading term in \eqref{finite}
is $m\kappa^2(3N/2)^{1/3}$ up to $O(m\kappa^2)$. Keeping the last
shell explicit preserves the fourth power of $\kappa$ in the error.
At $\alpha=1/137$ the bound \eqref{use} leaves one per cent of the
field energy available for a separate estimate of the field.

\subsection*{Hartree units}
To compare \eqref{finite} with the usual nonrelativistic formula,
set $m=1$. In Hartree units $c=\alpha^{-1}$ and the covariant
momentum is $-\mathrm{i}\nabla_{x_{\rm H}}+A_{\rm H}$. The change of units is
\begin{equation}\label{units}
 x_{\rm H}=\alpha x,\quad A(x)=\alpha A_{\rm H}(\alpha x),\quad
 \|B\|_2^2=\alpha\|B_{\rm H}\|_2^2,\quad
 \mathcal E=\alpha^2\mathcal E_{\rm H}.
\end{equation}
Thus the field energy takes the usual form
$\|B_{\rm H}\|_2^2/(8\pi\alpha^2)$ of nonrelativistic quantum
electrodynamics with this choice of vector potential.
The rest energy is $N/\alpha^2$, and the error in \eqref{finite}
becomes $O(\alpha^2 Z^4)$.

\subsection*{Why the endpoint is different}
An electron in the positive subspace of $D_A$ generally has a
negative component relative to the free massless operator
$\al\cdot p$. Since the perturbation itself creates this component,
we can express it as an integral containing $\al\cdot A+m\beta$.
At high momenta the integral supplies an inverse power of the
momentum. In the lowest angular momentum channel this decay
allows us to sum the error over all occupied states by the
exclusion principle.

Why compare with a massless operator even when $m>0$? Its spectral
projections commute with dilations. In the radial momentum
representation the projected Coulomb kernels therefore depend only
on the ratio of the two momenta. For a momentum of length $k$, the
change to $s=\log k$ turns the Coulomb term into a convolution.
This is the reason for using the Mellin transform.

In the channel $j=1/2$, the Fourier multiplier in $s$ of the critical
form behaves at low frequencies like that of a positive multiple of
$-\partial_s^2$ and tends to one at high frequencies
(Section~\ref{qual}). A fixed relative loss of kinetic energy would
make it negative near zero. In contrast, an error decreasing like
$k^{-\delta}$ for any $\delta>0$ becomes an exponentially decreasing
attraction in $s$. Provided its height stays below the high frequency
limit, we can estimate its effect by counting the negative eigenvalues
of a one-dimensional operator.

\emph{Plan of the proof.}
Section~\ref{scale} separates the errors. Section~\ref{qual} derives
the radial representation and uses it to prove stability for
sufficiently small $\alpha$. Readers interested only in this conclusion
may stop there. For the physical value of $\alpha$, we need the
sizes of the errors. Sections~\ref{principal}--\ref{cut} estimate
them, Section~\ref{remaining} excludes a loss for $j\ge3/2$, and
Section~\ref{count} counts the bound states in the remaining channel.
Table~\ref{costtable} collects the contributions. Appendix~\ref{params}
explains the numerical choices.

For the binding sums one can go directly from Theorem~\ref{sums}
to Section~\ref{sumproof}, using the spin count \eqref{pauli} and
the two bounds in Theorem~\ref{main} and Proposition~\ref{strengthened}.

\section{Scaling and decomposition of the energy}\label{scale}
\subsection*{The Sobolev constant and the size of the field}
To compare the magnetic kinetic energy with the free one we first
need to bound the multiplication operator $\al\cdot A$. For
$0<s<3/2$ let $S_s$ be the sharp scalar constant in
$\|u\|_{6/(3-2s)}\le S_s\|\,|p|^s u\|_2$. In the Coulomb gauge we
can improve on the constant obtained by applying this inequality
to the components of $A$ separately.

\begin{theorem}[Sobolev inequality for divergence-free fields]\label{sob}
If $A\in L^6(\R^3,\R^3)$, $\nabla A\in L^2$ and $\operatorname{div} A=0$,
then
\begin{equation}\label{sobA}
 \|A\|_6\le 2^{-1/6}S_1\|\nabla A\|_2 .
\end{equation}
Consequently, for every four-spinor $u\in H^{1/2}$,
\begin{equation}\label{sobM}
 \|(\al\cdot A)u\|=\|Au\|\le0.2316\|B\|_2\|\,|p|^{1/2}u\| .
\end{equation}
\end{theorem}
Appendix~\ref{sobsec} proves \eqref{sobA} by using the orthogonality
of $\widehat A(\mathbf k)$ and $\mathbf k$ before averaging over
directions. In fact the proof permits $(0.499998)^{1/6}$ in place
of $2^{-1/6}$, without determining the best constant.

The equality in \eqref{sobM} follows from $(\al\cdot A)^2=|A|^2$.
For the bound we apply H\"older's inequality to $|A|\,|u|$ and
the scalar Sobolev inequality to each spinor component, summing
the squares by the triangle inequality in $L^{3/2}$. Since
$S_1^2=(4/\pi^2)^{2/3}/3$ and $S_{1/2}^2=(4/\pi^2)^{1/3}/2$
\cite{Lieb}, the resulting constant is
$2^{-1/6}S_1 S_{1/2}<0.2316$. Ordinary Sobolev alone would give
$S_1 S_{1/2}=\sqrt{2/(3\pi^2)}\simeq0.260$. The field energy
available for a given bound on $\al\cdot A$ varies as the inverse
square of this constant, which explains the sensitivity to this
improvement (see the end of Section~\ref{count}).

\subsection*{The unit of momentum}
Every term of \eqref{result} is homogeneous of degree one under a
simultaneous change of momentum scale in the state, the field and the
mass. In fact the unitary dilation $f(x)\mapsto R^{-3/2}f(x/R)$,
together with $A(x)\mapsto R^{-1}A(x/R)$ and $m\mapsto m/R$,
divides the Dirac operator by $R$ up to unitary equivalence.
It therefore carries the positive spectral subspace onto the new
positive subspace, while both the Coulomb energy and $\|B\|_2^2$
are divided by $R$.

We exploit this freedom to make the perturbation small at momenta
above one. A large value of $d$ in the following choice makes the
coefficient of $\|B\|_2^2$ in the final bound small, but allows a
larger perturbation in the scaled problem. The factor $7/2$ keeps
the scaled mass at most $2/7<0.2316d$, so that the mass and the vector
potential can be estimated together. We use
\begin{equation}\label{unit}
 R=\tfrac72m+\|B\|_2^2/d^2,\qquad d=1.47,\qquad b=0.2316d .
\end{equation}
Choosing $R$ as our unit of momentum reduces the problem to $R=1$.
If both $m$ and $B$ vanish we may use any $R>0$ and let it decrease
to zero at the end. In the new variables, denoted by the same letters,
\begin{equation}\label{sc}
 0\le\chi=\tfrac72m\le1,\qquad \|B\|_2^2\le(1-\chi)d^2 .
\end{equation}
It now suffices to prove a numerical lower bound of $-11.60$.
The value $d=1.47$ and the other numerical choices result from
minimizing the estimated loss divided by $d^2$ subject to the
constraints of the proof. Appendix~\ref{params} explains the choices.
Only the inequalities verified there and in Appendix~\ref{arithmetic}
are needed.

\subsection*{The free comparison and the momentum cutoff}
We compare $D_A$ with $\al\cdot p$ even for $m>0$. The free massless
projections commute with dilations because in momentum space they
depend only on direction. This will give a convolution in the
logarithm of the radial momentum. The price for this simplification
is that we must estimate the mass as part of the perturbation,
\begin{equation}\label{freesigns}
 \Pi_\pm=\tfrac12\left(1\pm\frac{\al\cdot p}{|p|}\right),
 \qquad D_A-\al\cdot p=\al\cdot A+m\beta .
\end{equation}
By \eqref{sobM} the difference acts continuously from $H^{1/2}$ to
$L^2$. Since $\beta$ anticommutes with $\al\cdot A$ and $m=2\chi/7$,
the square of the difference satisfies, as a form on momenta at least one,
\begin{equation}\label{pert}
 |A|^2+m^2\le(1-\chi)b^2|p|+4\chi^2/49\le b^2|p|.
\end{equation}
The last step uses $2/7<b$.

To separate these momenta we use an IMS partition of unity in
momentum space. With $w^2+\ell^2=1$ we set
\begin{equation}\label{cutoffs}
 Q=\one_{[1,\infty)}(|p|),\quad w=(1-|p|^{-4})_+,\quad
 \ell=\sqrt{1-w^2},\qquad K_V=V-wVw-\ell V\ell .
\end{equation}
The fourth power makes $\ell(k)$ decay like $k^{-2}$ as the
momentum length $k$ tends to infinity. Thus $\ell^2$ is integrable
in three dimensions, which will give a uniform density bound for
the low momenta. Since $w$ vanishes for $k\le1$, we have $Qw=w$.
Functions of $|p|^{-1}$ defined only on $[0,1]$ will always act on
$\Ran Q$. We use $w,\ell$ for both the operators and their Fourier
multipliers.

\subsection*{Orbitals and the number of spin states}
By \eqref{sobM}, $\al\cdot A$ is infinitesimally bounded with respect
to $\al\cdot p$. Thus the Kato--Rellich theorem gives self-adjointness
of $D_A$ on $H^1$ with equivalent graph norm, and interpolation gives
$\mathcal D(|D_A|^{1/2})=H^{1/2}$. Both spaces are invariant under
$\Lambda_A$. We first consider finite sums
\begin{equation}\label{trials}
 0\le\gamma=\sum_i|f_i\rangle\langle f_i|\le\Lambda_A,\qquad
 f_i\in\Lambda_A H^1 ,
\end{equation}
with the occupation numbers included in the orbitals.

The positive projection allows only two spin states. To see the
consequence for traces, we square $D_A$ and denote either diagonal
block of $|D_A|$ by $\mathcal P_A$. With $\sig$ the Pauli matrices,
\begin{equation}\label{pauli}
 |D_A|=\operatorname{diag}(\mathcal P_A,\mathcal P_A),\quad
 \mathcal P_A=\sqrt{(\sig\cdot(p+A))^2+m^2},\quad
 0\le\Gamma=\gamma_{11}+\gamma_{22}\le1 .
\end{equation}
The last inequality follows by adding the diagonal blocks in
\begin{equation}
 \Lambda_A=\tfrac12\big(\one_{(0,\infty)}(|D_A|)+\sgn D_A\big),
 \qquad
 (\Lambda_A)_{11}+(\Lambda_A)_{22}=\one_{(0,\infty)}(\mathcal P_A).
\end{equation}
For $m>0$ the two diagonal blocks of $\sgn D_A$ are
$\pm m\mathcal P_A^{-1}$, so they cancel. For $m=0$ both vanish
since $D_A$ anticommutes with $\beta$ and we set $\sgn(0)=0$.
Consequently we can take the trace of two identical diagonal
blocks against the single density matrix $\Gamma$ with
$\tr\Gamma=\tr\gamma$. This observation also gives the multiplicity
in the radial eigenvalue estimate.

\subsection*{The extension to the half-line}
To compare $|D_A|$ with $|p|$ without losing any of the leading
kinetic energy, we use the Dirichlet-to-Neumann representation.
For one orbital $f\in\Lambda_A H^1$ the extension
$u(t)=e^{-t|D_A|}f$ solves $-u''+D_A^2u=0$ on $t>0$ with boundary
value $f$ and outward derivative $-u'(0)=|D_A|f$. Its energy is
\begin{equation}\label{extension}
 \br f{|D_A|f}=\int_0^\infty\big(\|u'\|^2+\|D_Au\|^2\big)\,\dd t ,
\end{equation}
since each term contributes half the energy by the spectral theorem.
We subtract the free extension of $(1-\ell)f$, leaving precisely
$\ell f$ on the boundary. The identity
$1-\ell=w^2/(1+\ell)$ will put the same high momentum cutoff
on both sides of the kinetic energy.

\begin{lemma}\label{energy}
Suppose $|A|^2+m^2\le b^2|p|$ on $\Ran Q$. For $f\in\Lambda_A H^1$
let $F=wf$ and $g(t)=e^{-t|p|}(1-\ell)f$. For every $0<\eta<1$,
\begin{equation}\label{single}
\begin{aligned}
 \br f{|D_A|f}
 &\ge\br F{|p|F}+\eta\br{\ell f}{|D_A|\ell f}
 -c_J\|(1-\ell)f\|^2\\
 &\quad+2\re\int_0^\infty\br{(\al\cdot p)g(t)}
               {(\al\cdot A+m\beta)u(t)}\,\dd t ,
 \qquad c_J=\frac{\eta^2b^2}{2(1-\eta^2)} .
\end{aligned}
\end{equation}
\end{lemma}
\begin{proof}
Set $v=u-g$. We expand the two squares in \eqref{extension} about
$g'$ and $(\al\cdot p)g$. In the mixed term we write
$D_Au-(\al\cdot p)g=(\al\cdot p)v+(\al\cdot A+m\beta)u$.
Since $g''=p^2g$, integration by parts gives
\begin{equation}
 2\re\int_0^\infty\big(\br{g'}{v'}+\br{|p|g}{|p|v}\big)\,\dd t
 =2\re\br{|p|(1-\ell)f}{\ell f}.
\end{equation}
There is no boundary term at infinity, even for $m=0$, since
$f\perp\ker D_A$ and the two extensions tend to zero in $H^1$.
Adding the energy of $g$ to this boundary term gives
$\br F{|p|F}$ because $(1-\ell)^2+2(1-\ell)\ell=w^2$.
The remaining mixed term is the integral in \eqref{single}.

For the last square we use the other decomposition
$D_Au-(\al\cdot p)g=D_Av+(\al\cdot A+m\beta)g$.
Now the perturbation acts on $g$, whose momenta are at least one.
Schwarz's inequality gives
\begin{equation}
 \|D_Au-(\al\cdot p)g\|^2
 \ge\eta^2\|D_Av\|^2-\frac{\eta^2 b^2}{1-\eta^2}\br g{|p|g}.
\end{equation}
Integrating $\|v'+\eta |D_A|v\|^2$ and using $v(0)=\ell f$ gives
$\int_0^\infty(\|v'\|^2+\eta^2\|D_Av\|^2)\,\dd t
\ge\eta\br{\ell f}{|D_A|\ell f}$. Since
$\int_0^\infty\br g{|p|g}\,\dd t=\|(1-\ell)f\|^2/2$,
we obtain the stated $c_J$.
\end{proof}

\subsection*{How the kinetic and Coulomb terms combine}
For the orbitals in \eqref{trials} let $F_i=wf_i$ and
$\xi_i=|p|^{1/2}F_i$. Splitting $F_i$ according to the two signs
in \eqref{freesigns} leaves a mixed Coulomb term. The condition
$f_i\in\Ran\Lambda_A$ allows us to write it in the same form as
the integral in Lemma~\ref{energy}. In fact
$u_i(t)=e^{-t|D_A|}f_i$ satisfies $u_i'=-D_Au_i$.
Differentiating $e^{-t|p|}w\Pi_-u_i(t)$, the free derivatives
cancel since $\Pi_-(\al\cdot p)=-|p|\Pi_-$. Integration gives
\begin{equation}\label{proj}
 \Pi_-F_i=\int_0^\infty e^{-t|p|}w\Pi_-(\al\cdot A+m\beta)e^{-t|D_A|}f_i\,\dd t .
\end{equation}
Inserting this expression in $-2\kk\re\br{\Pi_-V\Pi_+F_i}{\Pi_-F_i}$
and using $g_i(t)=e^{-t|p|}w(1+\ell)^{-1}F_i$ in \eqref{single}, we
obtain a single cross term $I$ with two contributions to its left factor,
\begin{align}
 \widetilde F_i&=(\al\cdot p)(1+\ell)^{-1}F_i-\kk\Pi_-V\Pi_+F_i,\label{leftfactor}\\
 I&=2\re\sum_i\int_0^\infty
 \br{e^{-t|p|}w\widetilde F_i}{(\al\cdot A+m\beta)e^{-t|D_A|}f_i}\,\dd t .
\end{align}
All these expressions are defined for the finite sums in \eqref{trials}.
In particular $V\Pi_+F_i\in L^2$ by Hardy's inequality.

The terms diagonal in the free signs form the critical quadratic form
\begin{equation}
 \mathfrak q(F)=\sum_i\left(\br{F_i}{|p|F_i}
          -\kk\sum_\pm\br{\Pi_\pm F_i}{V\Pi_\pm F_i}\right).
\end{equation}
Thus Lemma~\ref{energy} and the decomposition of $V$ in \eqref{cutoffs} give
\begin{equation}\label{split}
\begin{aligned}
 \tr(|D_A|-\kk V)\gamma\ge{}&
 \tr(\eta |D_A|-\kk V)\ell\gamma\ell+\mathfrak q(F)+I\\
 &-\kk\tr K_V\gamma-c_J\sum_i\|(1-\ell)f_i\|^2 .
\end{aligned}
\end{equation}
Increasing $\eta$ retains more kinetic energy at low momenta, but
increases the weight $c_J$ at high momenta. For the quantitative
bound we choose $\eta=0.815$ and replace $c_J$ by its upper bound
$0.11465$ from \eqref{n:low}.

\subsection*{Which terms have to be estimated?}
An error bounded by a constant is paid once for the whole atom.
A weight on each orbital must instead be summed over all the
electrons. We keep all such weights in the free form $\mathfrak q$,
together with a finite-rank term from the Coulomb localization,
and call the resulting form $\mathfrak q_{\rm rad}$.
The following inequality summarizes what we need from \eqref{split}.
Each loss denotes an upper bound independent of the number of electrons.
\begin{equation}\label{outlinebound}
 \tr(|D_A|-\kk V)\gamma\ge
 \mathfrak q_{\rm rad}
 -L_{\rm low}-L_{\rm comm}-L_{\rm neg}-L_{\rm loc}.
\end{equation}
The low momentum term gives $L_{\rm low}$. In moving $w$ through the
cross term we incur the commutator loss $L_{\rm comm}$.
The principal part contributes only weights, except that summing
the weight on the negative free component gives $L_{\rm neg}$.
Finally the remainder in localizing the Coulomb potential gives
$L_{\rm loc}$. The task left after these four estimates is to
bound the negative eigenvalues of $\mathfrak q_{\rm rad}$.
Table~\ref{costtable} gives the five contributions in decreasing
order.

\subsection*{Low momenta}
Near the nucleus we can estimate the attraction directly if we
have a uniform bound on the density. Since \eqref{pauli} gives
$0\le\ell\Gamma\ell\le\ell^2$, the density of $\ell\Gamma\ell$
is bounded by the spin trace of the diagonal of $\ell^2$,
\begin{equation}\label{densitylow}
 \frac{2}{(2\pi)^3}\int_{\R^3}\ell(|\mathbf k|)^2\,\dd\mathbf k
 =\frac{1/3+2-1/5}{\pi^2}=\frac{32}{15\pi^2}.
\end{equation}
For a radius $r>0$ let $V_{\rm cut}=\kk\min\{V,1/r\}$.
Integrating the discarded singularity $\kk V-V_{\rm cut}$ on the
ball of radius $r$ costs at most $(2\pi/3)(32/(15\pi^2))\kk r^2$.
For the bounded potential we use a magnetic Lieb--Thirring inequality.

Writing $X_-=\max\{-X,0\}$, we need, for Hermitian two by two matrix
potentials $V_{\rm mat}\in L^2$,
\begin{equation}\label{LT}
 \tr\big((p+A)^2\otimes1-V_{\rm mat}\big)_-^{1/2}
 \le0.029\int_{\R^3}\tr_{\mathbb C^2}(V_{\rm mat})_+^2\,\dd x .
\end{equation}
We give the constants since a sharper version of the middle step
will improve the range of $\alpha$. The classical phase space
constant for moment $s$ in dimension $d'$ is
\begin{equation}
 L^{\rm cl}_{s,d'}=(2\pi)^{-d'}\int_{\R^{d'}}(1-|\mathbf k|^2)_+^s\,\dd\mathbf k .
\end{equation}
We may replace $V_{\rm mat}$ by its positive part. Following
\cite[Section 4]{HLW}, we remove $A_1$ by a gauge transformation and
bound the remaining two-dimensional operator at fixed $x_1$ below
by minus its negative part. The latter acts as an operator-valued
potential in the first variable, so \cite[Theorem 3.1]{HLW} gives
the factor $2L^{\rm cl}_{1/2,1}$ and leaves moment one in two
dimensions. We now remove $A_2$ in each of these problems and apply
\cite[Proposition 12]{FHJN} with factor $1.456L^{\rm cl}_{1,1}$.
After removing $A_3$ in the last variable, the remaining moment
$3/2$ has the classical constant \cite{LW}. No derivative in an
already separated variable acts on the subsequent gauge transformations.
The product of the three classical constants is $L^{\rm cl}_{1/2,3}
=1/(32\pi)$, giving $2\cdot1.456/(32\pi)<0.029$. This argument
applies first to smooth compactly supported data. Approximation
in $L^6$ for $A$ and $L^2$ for $V_{\rm mat}$, followed by the
variational principle on finite-dimensional subspaces, proves \eqref{LT}.

For nonnegative self-adjoint $X,Y$ with $Y$ bounded and the right
side finite, the Birman--Koplienko--Solomyak inequality in the
form of \cite[(4) and Appendix A]{LSS} reads
\begin{equation}\label{bks}
 \tr(X-Y)_-\le\tr\big((X^2-Y^2)_-^{1/2}\big).
\end{equation}
We take $X=\mathcal P_A$ and $Y=V_{\rm cut}/\eta$.
The trace condition follows from \eqref{LT} because
$\mathcal P_A^2=(p+A)^2+\sig\cdot B+m^2$ and
$V_{\rm cut}^2/\eta^2-\sig\cdot B\in L^2$. Thus
\begin{equation}
 \tr(V_{\rm cut}-\eta\mathcal P_A)\ell\Gamma\ell
 \le\eta\tr(\mathcal P_A-V_{\rm cut}/\eta)_-
 \le\eta\tr\big((\mathcal P_A^2-V_{\rm cut}^2/\eta^2)_-^{1/2}\big).
\end{equation}
The two positive eigenvalue parts of $V_{\rm cut}^2/\eta^2-\sig\cdot B$
have squared sum at most $2(V_{\rm cut}^4/\eta^4+|B|^2)$. Adding
the cost of the discarded singularity and using
$\int V_{\rm cut}^4=16\pi\kk^4/(3r)$ yields
\begin{equation}\label{low}
 -\tr(\eta |D_A|-\kk V)\ell\gamma\ell
 \le\frac{64\kk r^2}{45\pi}
 +0.058\eta\left(\|B\|_2^2+\frac{16\pi\kk^4}{3r\eta^4}\right).
\end{equation}
The two radius-dependent terms are proportional to $r^2$ and
$1/r$. Their sum is least at $r^3=4\cdot0.058\,\kk^3(15\pi^2/32)/\eta^3$,
or $r\simeq1.138$ for $\eta=0.815$. With $r=1.14$ and
$\|B\|_2^2\le d^2$, \eqref{n:low} therefore gives $L_{\rm low}=1.697$.

\begin{table}[!htb]
\centering\small
\caption{Notation used in the comparison with the free massless operator.}\label{notation}
\renewcommand{\arraystretch}{1.1}
\begin{tabular}{@{}p{.30\linewidth}p{.68\linewidth}@{}}
\hline
Symbol & Meaning \\ \hline
$p,\ \mathbf k,\mathbf q,\ k,q$ & Momentum operator, Fourier variables and their lengths.\\
$D_A,\ \Lambda_A,\ \mathcal P_A$ & Magnetic Dirac operator, positive spectral projection and either diagonal block of $|D_A|$.\\
$\Pi_\pm,\ Q$ & Free massless projections and the cutoff $|p|\ge1$.\\
$F_i,\ \xi_i,\ \widetilde F_i$ & $wf_i$, $|p|^{1/2}F_i$ and the left factor in \eqref{leftfactor}.\\
$s,\ \rho$ & $\log k$ and $1/k=e^{-s}$ for $k\ge1$.\\
\hline
\end{tabular}
\end{table}

\section{Why small fields are harmless}\label{qual}
We can make the field as small as we wish by choosing a sufficiently
large unit of momentum. This costs a factor when we return to the
original units. If we are content with some positive range of the
fine-structure constant, we can afford that cost. We shall see why the
argument works even at the critical Coulomb coupling.

\begin{proposition}\label{qualitative}
Under the assumptions of Theorem~\ref{main} there is a universal
constant $C$ such that
\begin{equation}\label{soft}
 \tr(|D_A|-\kk V)\gamma\ge-C\big(m+\|B\|_2^2\big).
\end{equation}
\end{proposition}

\begin{proof}
\emph{How small must the errors be?}
At critical coupling we cannot spend a fixed fraction of the kinetic
energy at high momenta. We first show that we can spend a fraction
that decreases like any inverse power of the momentum.
For $F_i=wf_i$ our aim is to prove
\begin{equation}\label{absorb}
 \mathfrak q(F)\ge c_\delta\sum_i\|\,|p|^{(1-\delta)/2}F_i\|^2
 \qquad(\delta>0,\ c_\delta>0).
\end{equation}

The advantage of the massless comparison is that $\Pi_\pm$ commute
with dilations. In momentum space their ranges are parametrized by
the isometries $v\mapsto(v,\pm G_0v)/\sqrt2$ on two-spinors, where
$G_0$ is multiplication by $\sig\cdot\mathbf k/k$ and $k=|\mathbf k|$.
Thus the Coulomb operator within either subspace is $(V+G_0VG_0)/2$.
Equivalently, $\sum_\pm\Pi_\pm V\Pi_\pm$ has this operator on
both diagonal blocks and zero off-diagonal blocks.
For total angular momentum $j$, the map $G_0$ interchanges the orbital
angular momenta $l=j-1/2$ and $l+1$ \cite{FSW}.

We use radial coefficients $u(k)/k$ so that the norm squared of a
radial component is $\int_0^\infty|u(k)|^2\,\dd k$.
For orbital angular momentum $l$ the Funk--Hecke formula applied to
$1/(2\pi^2|\mathbf k-\mathbf q|^2)$ gives the Coulomb kernel
$\pi^{-1}Q_l((k^2+q^2)/(2kq))$. With $\mathsf P_l$ the Legendre
polynomial, Rodrigues' formula and $l$ integrations by parts give
\begin{equation}\label{radfree}
 Q_l(z)=\frac12\int_{-1}^1\frac{\mathsf P_l(t)}{z-t}\,\dd t
 =\frac12\int_{-1}^1
 \left(\frac{1-t^2}{2(z-t)}\right)^l\frac{\dd t}{z-t},\qquad z>1 .
\end{equation}
Since the factor raised to the $l$th power lies between zero and one,
both $Q_l$ and $Q_l-Q_{l+1}$ are positive and decrease with $l$.
Consequently the largest attractive kernel occurs for $j=1/2$.

Now the argument $(k^2+q^2)/(2kq)=\cosh(\log k-\log q)$ explains
the change of variables $s=\log k$. For a radial component $u$ of
$f_i$ set $f(s)=k w(k)u(k)$. The factor $k$ absorbs the Jacobian
in each variable of the Coulomb integral, and $\|f\|_2^2$ is the
kinetic energy of the corresponding component of $F_i$. At $j=1/2$
the resulting form is
\begin{equation}\label{freeform}
 \mathfrak q_0[f]=\|f\|_2^2-\br{f}{K_0*f},\qquad
 K_0(s)=\frac{\kk}{2\pi}(Q_0+Q_1)(\cosh s).
\end{equation}
For every $j$ the form is bounded below by $\mathfrak q_0[|f|]$.

Criticality means exactly that $K_0$ has integral one. To verify this,
expand $Q_0(\cosh s)=\log\coth(|s|/2)$ and use $Q_1(z)=zQ_0(z)-1$.
For $s\ne0$ this gives
\begin{equation}\label{Qseries}
 Q_0(\cosh s)=\sum_{r\ {\rm odd}}\frac2r e^{-r|s|},\qquad
 Q_1(\cosh s)=\sum_{r\ {\rm even}}\frac{2r}{r^2-1}e^{-r|s|},
 \qquad r\ge1 .
\end{equation}
The integrals over $\R$ are $4\sum_{r\ {\rm odd}}r^{-2}=\pi^2/2$
and $4\sum_{r\ {\rm even}}(r^2-1)^{-1}=2$, respectively.
By the definition of $\kk$ and the evenness of $K_0$ we can therefore
write the form as an integral of squared differences,
\begin{equation}\label{diff}
 \mathfrak q_0[f]=\int_0^\infty K_0(t)\|f-f(\cdot-t)\|_2^2\,\dd t .
\end{equation}
With $z$ the square of the frequency, its Fourier multiplier in $s$
is $2\int_0^\infty K_0(t)(1-\cos(\sqrt z\,t))\,\dd t$. Since
$K_0$ has a finite second moment, the multiplier behaves at zero
like $z\int_0^\infty t^2K_0(t)\,\dd t$. Thus a fixed loss in the
kinetic energy would give a negative multiplier near zero.

The cutoff now matters. Both $f$ and $f(\cdot-t)$ vanish on $s<0$
when $t>0$, so multiplication by $e^{-\delta s/2}$ can only decrease
the norm of their difference. Translation by $t$ multiplies the
weighted norm by $e^{-\delta t/2}$. The reverse triangle inequality
therefore gives
\begin{equation}
 \|f-f(\cdot-t)\|_2\ge
 (1-e^{-\delta t/2})\|e^{-\delta s/2}f\|_2 .
\end{equation}
Applying this to $|f|$ in \eqref{diff} proves \eqref{absorb} with
$c_\delta=\int_0^\infty K_0(t)(1-e^{-\delta t/2})^2\,\dd t$, since
$e^{-\delta s}=k^{-\delta}$.

\smallskip\noindent\emph{Making the errors small.}
For this proof only, dilate by $R=\varepsilon^{-2}(m+\|B\|_2^2)$
with $0<\varepsilon\le1$, using any $R>0$ if both terms vanish.
In the new variables $m\le\varepsilon^2$ and $\|B\|_2\le\varepsilon$,
so the ordinary Sobolev inequalities give
$|A|^2+m^2\le C\varepsilon^2(|p|+1)$. In particular
$\|(\al\cdot A+m\beta)u\|\le\frac12\|\,|p|u\|+C\|u\|$.
Comparing the graph norms in both directions and taking square
roots shows that $|p|+1$ and $|D_A|+1$ are comparable as forms with
absolute constants. With $\eta=1/2$ in \eqref{split} the last
term then costs at most $C\varepsilon^2\sum_i\|F_i\|^2$, and the
argument for \eqref{low} with truncation radius one bounds the
low momentum term below by $-C$.

We want the same high momentum cutoff on both orbitals in $I$ so
that \eqref{absorb} applies to both. Since $wQ=w$, moving $w$ to
the right gives $I=I_0+I_1$, where
\begin{align}
 I_0&=2\re\sum_i\int_0^\infty
      \br{e^{-t|p|}Q\widetilde F_i}{(\al\cdot A+m\beta)e^{-t|D_A|} F_i}\,\dd t ,
      \label{principalpart}\\
 I_1&=2\re\sum_i\int_0^\infty
      \br{e^{-t|p|}Q\widetilde F_i}{[w,(\al\cdot A+m\beta)e^{-t|D_A|}] f_i}\,\dd t .
      \label{commpart}
\end{align}
In $I_0$ the two factors have different orders in momentum.
The first contains a full derivative and the second costs half
a derivative by Sobolev's inequality. We balance them by using the
weights $t^{1/2}$ and $t^{-1/2}$ in Schwarz's inequality. Since
$|p|\ge1$ on $\Ran Q$, we can also transfer the factor $e^{-t/2}$
from the left to the right to ensure decay in both integrals.

For the first factor we need
$\|\,|p|^{-3/4}V|p|^{-1/4}\|\le2$, which follows by interpolation
between Hardy's inequality $\|V|p|^{-1}\|\le2$ and its adjoint.
One can first test $|p|^{-z}V|p|^{z-1}$ on vectors with momentum in a
compact annulus and use unitarity of the imaginary powers.
For the second factor we use $|A|^2+m^2\le C\varepsilon^2(|D_A|+1)$.
The spectral theorem now gives
\begin{align}
 \int_0^\infty t^{1/2}\|e^{-t(|p|-1/2)}Q\widetilde F_i\|^2\,\dd t
 &\le C\|\,|p|^{-3/4}Q\widetilde F_i\|^2\le C\|\,|p|^{1/4}F_i\|^2,\\
 \int_0^\infty t^{-1/2}\|(\al\cdot A+m\beta)e^{-t(|D_A|+1/2)}F_i\|^2\,\dd t
 &\le C\varepsilon^2\br{F_i}{(|D_A|+1)^{1/2}F_i}
 \le C\varepsilon^2\|\,|p|^{1/4}F_i\|^2 .
\end{align}
Thus $|I_0|\le C\varepsilon\sum_i\|\,|p|^{1/4}F_i\|^2$, precisely the
weight in \eqref{absorb} for $\delta=1/2$.

\smallskip\noindent\emph{Why no factor $N$ occurs.}
In $I_1$ the orbital on the right has no cutoff. We can nevertheless
sum over all orbitals because $\gamma\le1$ implies
$\sum_i\|Xf_i\|^2\le\|X\|_{\HS}^2$ for every Hilbert--Schmidt
operator $X$. To apply this observation to the commutator,
note that $[w,D_A]=[w,\al\cdot A]$. Its Fourier kernel
contains the difference $w(k)-w(q)$, and
\begin{equation}
 \int_{\R^3}|w(|\mathbf k|)-w(|\mathbf k-\mathbf t|)|^2\,\dd\mathbf k
 \le |\mathbf t|^2\|\nabla_{\mathbf k}w\|_2^2 .
\end{equation}
Consequently $\|[w,D_A]\|_{\HS}\le C\|\nabla A\|_2
\le C\varepsilon$, first for smooth compactly supported $A$ and then
by approximation in the gradient norm and in $L^6$.
Taking the absolute value of the Dirac operator preserves this
bound. In its two spectral variables the commutator is multiplied
by the divided difference of $t\mapsto |t|$, of modulus at most one.
On bounded spectral intervals this follows for polynomials by
telescoping and then for smooth functions by approximation in $C^1$.
Approximating $|t|$ by $\sqrt{t^2+\delta^2}$, taking $\delta$ to
zero and increasing the intervals gives the assertion by weak
lower semicontinuity.

Since $\|(\al\cdot A+m\beta)e^{-v|D_A|}\|\le C\varepsilon(1+v^{-1/2})$,
Duhamel's formula for $[w,e^{-t|D_A|}]$ gives
\begin{equation}
 \|[w,(\al\cdot A+m\beta)e^{-t|D_A|}]\|_{\HS}
 \le C\varepsilon\big(1+\varepsilon(t+\sqrt t)\big).
\end{equation}
For the first factor in \eqref{commpart} the bound
$\|e^{-t|p|}Q\widetilde F_i\|\le Ct^{-3/4}e^{-t/2}\|\,|p|^{-3/4}Q\widetilde F_i\|$
is integrable even after multiplication by the preceding estimate.
Schwarz's inequality in the orbital index therefore yields
\begin{equation}
 |I_1|\le C\varepsilon\left(\sum_i\|\,|p|^{1/4}F_i\|^2\right)^{1/2}.
\end{equation}

\smallskip\noindent\emph{Localizing the Coulomb potential.}
Here, too, we need one factor $w$ and a Hilbert--Schmidt operator.
The kernel of $K_V$ vanishes for $k,q\le1$, so by symmetry we
may first consider $k>q$ and divide by $w(k)$ at the larger
momentum. On each two-spinor block let $\mathcal L$ be the
kernel of $\kk K_V$ restricted to $k>q$, $k>1$, divided by $w(k)$.
Then $\kk K_V=w\mathcal L+\mathcal L^*w$. With $y=q/k$ the
identity $\int_{-1}^1(k^2+q^2-2kqu)^{-2}\,\dd u=2/(k^2-q^2)^2$
gives, including the spin multiplicity,
\begin{equation}\label{measure}
 \|\mathcal L\|_{\HS}^2=8(\kk/\pi)^2\int_1^\infty k\,\dd k\int_0^1
 \frac{y^2}{(1-y^2)^2}
 \left(\frac{1-w(k)w(ky)-\ell(k)\ell(ky)}{w(k)}\right)^2\,\dd y .
\end{equation}
The apparent singularity at $y=1$ disappears because $w^2+\ell^2=1$
and $w$ increases while $\ell$ decreases. In fact
\begin{equation}\label{cutdiff}
 \frac{1-w(k)w(q)-\ell(k)\ell(q)}{w(k)}
 =(w(k)-w(q))\frac{\ell(q)-\ell(k)w(q)/w(k)}{\ell(k)+\ell(q)}
 \le w(k)-w(q).
\end{equation}
For $q<1$ we have $w(k)-w(q)=1-k^{-4}\le2(1-y^2)$, so this part
is bounded by a constant times $\int_1^\infty k\,k^{-3}\,\dd k$.
For $q>1$ we have $w(k)-w(q)=q^{-4}(1-y^4)$, so substituting
$k=q/y$ leaves at most a constant times
$\int_1^\infty q^{-7}\,\dd q$. Hence \eqref{pauli} gives
$|\kk\tr K_V\gamma|\le2\|\mathcal L\|_{\HS}
(\sum_i\|F_i\|^2)^{1/2}$.

\smallskip\noindent\emph{Conclusion and passage to the form domain.}
Since $F_i$ has momenta at least one, $\|F_i\|\le\|\,|p|^{1/4}F_i\|$.
Applying Young's inequality to the two square roots in the bounds
for $I_1$ and the localization error gives
\begin{equation}
 \tr(|D_A|-\kk V)\gamma\ge \mathfrak q(F)
       -C\varepsilon\sum_i\|\,|p|^{1/4}F_i\|^2-C/\varepsilon .
\end{equation}
We fix $\varepsilon$ so small that $C\varepsilon<c_{1/2}$ in
\eqref{absorb}. Undoing the dilation then proves \eqref{soft}
for finite sums of orbitals in the operator domain. If both $m$
and $B$ vanish, we may let the arbitrary $R$ tend to zero.

The following approximation applies equally to Theorem~\ref{main}.
Take finite partial sums in the spectral decomposition of $\gamma$
and project their orbitals by $\one_{[0,\lambda]}(|D_A|)$.
The projected density matrices remain bounded by $\Lambda_A$ and
their orbitals belong to $H^1$. As $\lambda\to\infty$ the orbitals
converge in the form norm. The Coulomb terms converge as well
by Kato's inequality $V\le(\pi/2)|p|$ and equivalence of the form
norms of $|D_A|+1$ and $|p|+1$. Finally, on increasing the number of orbitals, both
positive traces converge monotonically to the corresponding traces
for $\gamma$.
\end{proof}

Thus the field energy pays for the magnetic loss whenever
$1/(8\pi\alpha)\ge C$ in \eqref{soft}. The cost of the proof
is a factor $\varepsilon^{-2}$ from rescaling on top of the loss
$C/\varepsilon$ in the scaled variables. To reach the physical
fine-structure constant we shall instead keep the attractive
weights in the radial problem and estimate the energy of the
states they bind.

\section{The principal part of the cross term}\label{principal}
We return to the scale \eqref{sc} for the rest of the proof of
Theorem~\ref{main}. In \eqref{principalpart} the same cutoff acts on
both orbitals. This allows us to estimate $I_0$ by two quadratic forms
in $F_i$. Our first task is to decide how much decay at large momentum
we can give each of them.

\smallskip\noindent\emph{Choosing the powers.}
In Section~\ref{qual} we used $t^{1/2}$ and $t^{-1/2}$ as weights in
Schwarz's inequality. If we use $t^{2a-1}$ and $t^{1-2a}$ instead,
the same interpolation and spectral calculus bound the integrals by constant
multiples of $\|\,|p|^{1-a}F_i\|^2$ and $\|\,|p|^{a-1/2}F_i\|^2$.
Relative to $\|\xi_i\|^2$ the two weights at momentum $k\ge1$ are
therefore, with $\rho=1/k$,
\begin{equation}\label{powers}
 \rho^{2a-1},\qquad \rho^{2-2a}.
\end{equation}
Both decay precisely when $1/2<a<1$, and at $a=3/4$ they coincide.
Young's inequality will give the first weight a small coefficient
$\tau_0$ and the second a coefficient proportional to $b^2/\tau_0$.
We can give the latter more decay by decreasing $a$ slightly.
Balancing the two contributions in the radial problem led us to
$a=23/32$ and $\tau_0=0.140$, with powers $7/16$ and $9/16$.

A second choice concerns the two exponentials. Replacing $|p|,|D_A|$ by
$|p|-h,|D_A|+h$ leaves the integrand unchanged, since the two scalar
exponentials cancel. For $0<h<1$ this keeps both operators away from
zero, as $|p|\ge1$ on $\Ran Q$. The price is an increase in the sum
\begin{equation}
 \Sigma_{a,h}=\sum_i\|(|p|-h)^{-a}Q\widetilde F_i\|^2 ,
\end{equation}
where the power acts on $\Ran Q$. We use the shift $0.24$ here.
The commutator estimate will involve the same sum with $a=1$, $h=0$.

\smallskip\noindent\emph{Comparing the two kinetic energies.}
The perturbation is bounded in terms of $|p|$, whereas the semigroup
on its right is generated by $|D_A|$. We therefore need an upper bound
on $|p|$ in terms of $|D_A|$. Later we shall need the reverse bound to
return to free momentum space. Since $\beta$ anticommutes with
$(\al\cdot(p+A))$, we have $|D_A|^2=(\al\cdot(p+A))^2+m^2$. Writing
$\al\cdot p=\al\cdot(p+A)-\al\cdot A$ and using \eqref{sobM} and
\eqref{sc}, we obtain from Young's inequality, for $0<\varepsilon<1$,
\begin{align}
 |p|^2&\le \frac{|D_A|^2-m^2}{1-\varepsilon}+\frac{b^2}{\varepsilon}|p|,\\
 |D_A|^2&\le(1+\varepsilon)|p|^2+(1+1/\varepsilon)b^2|p|+m^2 .
\end{align}
Larger $\varepsilon$ reduces the term linear in $|p|$ at the expense
of the leading coefficient. We choose it separately in the two bounds.
Completing the square in the first with $\varepsilon=0.14$ gives
\begin{equation}\label{major}
 \left(|p|-\frac{b^2}{0.28}\right)^2\le\frac{|D_A|^2+0.3853^2}{0.86},
 \qquad
 |p|\le\frac{\sqrt{|D_A|^2+0.3853^2}+0.3853}{\sqrt{0.86}},
\end{equation}
since $b^2\sqrt{0.86}/0.28<0.3853$. In taking square roots we used
$|p|-b^2/0.28\le\bigl|\,|p|-b^2/0.28\bigr|$. If we keep $\varepsilon$ arbitrary and
bound the square root by the sum, we get the simpler estimate on
the left below. Completing the square in the second bound with
$\varepsilon=1/8$ gives the estimate on the right, since $m\le2/7<4b^2$.
\begin{equation}\label{simple}
 |p|\le\frac{|D_A|}{\sqrt{1-\varepsilon}}+\frac{b^2}{\varepsilon}
 \quad(0<\varepsilon<1),\qquad |D_A|\le\sqrt{1.125}\,(|p|+4b^2).
\end{equation}

\smallskip\noindent\emph{Keeping a contribution for the mass.}
The negative free component will cost us a term proportional to
$\chi$ in Section~\ref{occ}. We can allow for it here because the
magnetic contribution to the squared perturbation decreases with
$\chi$. In fact, \eqref{sc} and \eqref{major} give
\begin{equation}\label{massshare}
 |A|^2+m^2\le (1-\chi)b^2|p|+\frac4{49}\chi^2
 \le (1-\chi/7)b^2\,\frac{\sqrt{|D_A|^2+0.3853^2}+0.3853}{\sqrt{0.86}}.
\end{equation}
The fraction on the right is at least $2\cdot0.3853/\sqrt{0.86}$,
so by \eqref{n:principal} only $6/7$ of the saving proportional to
$\chi$ is needed for $4\chi^2/49$.

To put the power $1-a=9/32$ on the right of the perturbation we
divide the squared weight by $(|D_A|+0.24)^{9/16}$. Thus we use
\begin{align}
 \Phi(t)&=\frac{\sqrt{t^2+0.3853^2}+0.3853}{(t+0.24)^{9/16}},\\
 X&=(\al\cdot A+m\beta)(|D_A|+0.24)^{-9/32}\Phi(|D_A|)^{-1/2},\qquad
 \|X\|^2\le \frac{(1-\chi/7)b^2}{\sqrt{0.86}} .
\end{align}
The norm bound follows from \eqref{massshare}, since the functions
of $|D_A|$ in $X$ multiply to $(\sqrt{|D_A|^2+0.3853^2}+0.3853)^{-1/2}$.

\smallskip\noindent\emph{Integration in time.}
Schwarz's inequality in time suggested the powers in \eqref{powers}.
To improve the constant we integrate in time before taking the norm,
using the Fourier argument for inequalities of Heinz type. For matrices
the resulting estimate is Kosaki's weak matrix Young inequality
\cite[Theorem~6, p.~442]{Kosaki}. In his notation we take
$p=1/a$ and $q=1/(1-a)$ and replace $A$ and $B$ by $pA$ and $qB$,
respectively. This turns $p^{-1}AX+q^{-1}XB$ into $AX+XB$.
We include the argument to keep track of the constant and the domains.

Let $z$ and $t$ be the spectral variables of $|p|-0.24$ on $\Ran Q$
and of $|D_A|+0.24$, respectively. Integration in semigroup time gives
the denominator $z+t$. When we test against $(|p|-0.24)^{-a}Q\widetilde F_i$
and $\Phi(|D_A|)^{1/2}F_i$, the factor multiplying the matrix elements
of $X$ is
\begin{equation}
 \frac{z^a t^{1-a}}{z+t}
 =\frac12\int_{\R}\frac{\exp(\mathrm{i}y\log(z/t))}
                    {\sin\pi(a-\mathrm{i}y)}\,\dd y,\qquad z,t>0.
\end{equation}
This identity follows by Fourier inversion of $e^{as}/(1+e^s)$,
whose Fourier transform we obtain by the substitution $u=e^s$
and the beta integral. In operator terms the exponential in the
integrand replaces $QX$ by $(|p|-0.24)^{\mathrm{i}y}QX(|D_A|+0.24)^{-\mathrm{i}y}$. Since
both imaginary powers are unitary on their respective spaces, the
resulting operator has norm at most $C_a\|X\|$, where
\begin{equation}
 C_a=\int_0^\infty\frac{\dd y}{\sqrt{\sin^2(\pi a)+\sinh^2(\pi y)}}
 =\frac12\sum_{r\ge0}\left(\frac{\binom{2r}{r}}{4^r}\right)^2
                  \sin^{2r}(7\pi/32),\qquad C_a^2<0.32075 .
\end{equation}
The series follows by substituting $\tanh(\pi y)=\sin\varphi$ and
expanding the inverse square root. One may first restrict both
spectral variables to bounded intervals. The norm bound in the Fourier
integral is integrable. In the semigroup integral $Q$ gives exponential
decay for large time, while the orbitals belong to the operator domain
at time zero. We may therefore remove these restrictions.

Schwarz's inequality for the sum over $i$, followed by
$2uv\le\tau_0 u^2+v^2/\tau_0$, gives
\begin{equation}
 |I_0|\le \tau_0 \Sigma_{a,0.24}
   +(1-\chi/7)\frac{0.32075 b^2}{\tau_0\sqrt{0.86}}\sum_i\br{F_i}{\Phi(|D_A|)F_i}.
\end{equation}

\smallskip\noindent\emph{Returning to the free momentum.}
To use both bounds in \eqref{simple}, we seek a majorant of $\Phi$
consisting of an increasing fractional power and a decreasing
resolvent. The power should reproduce the large $t$ behaviour.
The coefficient of $1/t$ in $\Phi(t)/t^{7/16}$ is
$0.3853-9\cdot0.24/16=0.2503$, just below the coefficient
$7\cdot0.58/16$ in $(t+0.58)^{7/16}/t^{7/16}$. At zero the shifted
power is too small, but a resolvent can make up the difference
at little cost for large $t$. This leads to
\begin{equation}\label{phi}
 \Phi(t)\le(t+0.58)^{7/16}+\frac{0.144}{t+0.14}\qquad(t\ge0).
\end{equation}
The shift in the denominator is chosen so that \eqref{simple}
with $\varepsilon=0.56$ gives $|D_A|+0.14\ge\sqrt{0.44}\,|p|\ge0.663|p|$.
With this shift, $t=0.1$ alone requires a numerator greater than
$0.142$. We verify that $0.144$ suffices in Appendix~\ref{arithmetic}
after \eqref{n:principal}.

For the fractional power we apply operator monotonicity to the
upper bound on $|D_A|$ in \eqref{simple}. For the resolvent we use
the lower bound on $|D_A|+0.14$, since inversion reverses the inequality.
One may first add a positive constant to both sides and then let it
decrease to zero on $\Ran Q$. We write $V_{\rm cross}$ for the weight
from the cross term. Since $\xi_i=|p|^{1/2}F_i$, we obtain
\begin{align}
 |I_0|&\le\tau_0 \Sigma_{a,0.24}+
     (1-\chi/7)\sum_i\br{\xi_i}{V_{\rm cross}(|p|^{-1})\xi_i},\label{maincurrent}\\
 V_{\rm cross}(\rho)&=0.29384\left[\rho^{9/16}(1+1.0105 \rho)^{7/16}
                 +\frac{0.144}{0.663}\rho^2\right].
\end{align}
The two rounded constants follow from \eqref{n:principal}.

\section{The commutators}\label{commsec}
The commutator term $I_1$ in \eqref{commpart} contains a difference
of two cutoff values. In momentum space this difference supplies the
factor needed to estimate the error by $\|\nabla A\|_2$. We use
a Hilbert--Schmidt norm so that summing over the occupied orbitals
costs no factor $N$. With $\Sigma_{1,0}$ as in Section~\ref{principal},
our estimate is
\begin{equation}\label{comm}
 |I_1|\le2\cdot0.3792\sqrt{\Sigma_{1,0}}
           \le \tau_1 \Sigma_{1,0}+0.3792^2/\tau_1 .
\end{equation}
A larger $\tau_1$ decreases the last term but increases the attraction
in the radial form. We use $\tau_1=0.130$.

\subsection*{A Hilbert--Schmidt estimate}
The two commutators come from the perturbation and the semigroup,
respectively. On two-spinors they involve
\begin{equation}
 \mathcal C=[w,\sig\cdot A],\qquad \mathcal C_{\mathcal P}=[w,\mathcal P_A],\qquad
 \mathcal M(X)=\int_0^\infty |p| Q e^{-t|p|} X e^{-t\mathcal P_A}\,\dd t .
\end{equation}
On the space of Hilbert--Schmidt operators the spectral projections
of $|p|$ acting on the left and of $\mathcal P_A$ acting on the right commute.
The multiplier for $\mathcal M$ in their joint spectral resolution
is $\one_{k\ge1}k/(k+t)$, where $t$ denotes the spectral variable
of $\mathcal P_A$. Hence $\mathcal M$ is a contraction. For $\mathcal C$
we shall gain a further factor in the squared norm.
\begin{equation}\label{hs}
 \|\mathcal C_{\mathcal P}\|_{\HS}\le\|\mathcal C\|_{\HS}\le
 \frac{4\sqrt{1-\chi}\,d}{\sqrt{21}\pi}<0.409,\qquad
 \|\mathcal M(\mathcal C)\|_{\HS}^2\le\tfrac12\|\mathcal C\|_{\HS}^2 .
\end{equation}

With our Fourier convention the kernel of $\mathcal C$ is
\begin{equation}
 (2\pi)^{-3/2}(w(k)-w(q))\sig\cdot\widehat A(\mathbf k-\mathbf q).
\end{equation}
The spin trace of $|\sig\cdot z|^2$ is $2|z|^2$ even for complex $z$.
For fixed $\mathbf t=\mathbf k-\mathbf q$, translation of $w$ in the
direction of $\mathbf t$ bounds the integral of the squared difference
by $|\mathbf t|^2\|\nabla_{\mathbf k} w\|_2^2/3$, since radial symmetry
gives the same derivative norm in all directions. Therefore
\begin{equation}
 \|\mathcal C\|_{\HS}^2\le
 \frac{2\|\nabla A\|_2^2}{3(2\pi)^3}\|\nabla_{\mathbf k} w\|_2^2,\qquad
 \|\nabla_{\mathbf k} w\|_2^2=4\pi\cdot16/7 .
\end{equation}
Approximation in the gradient norm extends the calculation from
smooth potentials to the stated class. The kernels converge in
Hilbert--Schmidt norm and, by convergence in $L^6$, the corresponding
commutators converge as forms on $H^1$.

For the comparison with $\mathcal C_{\mathcal P}$ we apply the divided
difference argument of Section~\ref{qual} to the absolute value
of $D_A$. The divided difference of $t\mapsto|t|$
has modulus at most one. Since $[w,|D_A|]$ has two diagonal blocks
$\mathcal C_{\mathcal P}$ and $[w,D_A]$ has two off-diagonal blocks
$\mathcal C$, the resulting inequality reads
$2\|\mathcal C_{\mathcal P}\|_{\HS}^2\le2\|\mathcal C\|_{\HS}^2$.

\subsection*{The factor one half}
The gain in \eqref{hs} is needed to reach the physical coupling.
If we use only the contraction bound, the calculation below replaces
$0.3792^2/\tau_1$ in \eqref{comm} by
\begin{equation}
 \frac{16d^2}{21\pi^2\tau_1}(1+0.65b)^2\simeq1.914 .
\end{equation}
With all other entries of Table~\ref{costtable} unchanged, the
total loss becomes about $12.396$. The required lower bound on
$1/\alpha$ would then be about $144.17$. To recover the factor
$1/2$ we exploit the symmetry between the two momenta in the kernel.

From \eqref{simple} with $\varepsilon=0.4$ we get
$\mathcal P_A\ge\sqrt{0.6}(|p|-b^2/0.4)\ge0.774|p|-0.225$ on two-spinors.
At a fixed left momentum $k\ge1$, the operators on the right satisfy
\begin{equation}
 \left(\frac{k}{k+\mathcal P_A}\right)^2\le\frac{k}{k+2\mathcal P_A}
 \le\frac{k}{k+1.548|p|-0.45} .
\end{equation}
The first bound is scalar in $\mathcal P_A$. The second follows by inversion,
since $k-0.45>0$. By applying these bounds to the rows of the kernel
we can estimate $\|\mathcal M(\mathcal C)\|_{\HS}^2$ by the integral
over $\dd\mathbf k\,\dd\mathbf q$ of
\begin{equation}
 g(k,q)\,\tr_{\mathbb C^2}|\mathcal C(\mathbf k,\mathbf q)|^2,\qquad
 g(k,q)=\frac{k}{k+1.548q-0.45}\quad(k\ge1),
\end{equation}
with $g=0$ for $k<1$. Since $\mathcal C^*=-\mathcal C$, the measure
with density $\tr_{\mathbb C^2}|\mathcal C(\mathbf k,\mathbf q)|^2$
is symmetric. For $k,q\ge1$ we have $g(k,q)\le k/(k+q)$ because
$1.548q-0.45\ge q$. Interchanging the variables gives the factor
$1/2$ on this region.

On $k\ge1>q$ it suffices to show that the weighted integral of $g$
is at most that of one, since $g$ vanishes on the reflected region.
At fixed $\mathbf t$ the density on $k\ge1>q$ is a factor depending
on $\mathbf t$ times $w(k)^2$. A positive excess requires
$q<0.225/0.774<0.292$, and throughout the latter ball
\begin{equation}
 g(k,q)-1\le\frac{0.45}{1-0.45}\frac1k<\frac{0.83}k.
\end{equation}
We compensate for this excess by a deficit on a disjoint annulus
where $g<1$. We want to increase $k$ only moderately, keep
$\mathbf t$ fixed and gain enough volume to offset $0.83/k$.
A fourfold increase of area in the perpendicular plane suffices,
since $4\cdot0.30>0.83$.

We decompose $\mathbf q$ into components parallel and perpendicular
to $\mathbf t$. Keeping the parallel component and the azimuthal
angle fixed, we define the new perpendicular radius by
\begin{equation}
 |\mathbf q'_\perp|^2=\tfrac12+4|\mathbf q_\perp|^2,\qquad
 \mathbf k'=\mathbf t+\mathbf q' .
\end{equation}
This map is one-to-one up to null sets and has Jacobian four.
Since $(q')^2\le1/2+4\cdot0.292^2$ and
$(k')^2-k^2\le1/2+3\cdot0.292^2$, we have $0.7<q'<1$ and
$k\le k'\le\sqrt2\,k$. It follows that
\begin{equation}
 1-g(k',q')\ge
 \frac{1.548\cdot0.7-0.45}{\sqrt2+1.548\cdot0.7-0.45}\frac1k
 >\frac{0.30}k,\qquad w(k')\ge w(k).
\end{equation}
Thus the integral of $1-g$ over the image exceeds the integral
of $g-1$ over $q<0.292$ in the mixed region. Elsewhere in this
region $g\le1$, which proves \eqref{hs}. The scalar inequalities
are collected in \eqref{n:comm}.

\subsection*{Combining the commutators}
On two-spinors let
\begin{equation}
 R_X=\int_0^\infty Qe^{-t|p|} X e^{-t\mathcal P_A}\,\dd t,\qquad
 X=\sig\cdot A,\ 1 .
\end{equation}
For $X=1$ the decay on $\Ran Q$ gives $\|R_1\|\le1$.
For $X=\sig\cdot A$ we use $\|Xu\|^2\le b^2\br{u}{|p|u}$ and
$|p|\le(\mathcal P_A+0.225)/0.774$. To absorb the square root of $\mathcal P_A+0.225$
we move the factor $e^{0.225t}$ to the first semigroup. For unit
vectors $f,g$, Schwarz's inequality and the spectral theorem give
\begin{align}
 |\br{f}{R_{\sig\cdot A}g}|^2
 &\le \frac{b^2}{0.774}\int_0^\infty\|Qe^{-t(|p|-0.225)}f\|^2\,\dd t\notag\\
 &\quad\times\int_0^\infty\|(\mathcal P_A+0.225)^{1/2}e^{-t(\mathcal P_A+0.225)}g\|^2\,\dd t\\
 &\le\frac{b^2}{4\cdot0.774\cdot0.775}<(0.65 b)^2 .
\end{align}

To estimate the commutator of the semigroup we insert Duhamel's
formula $[w,e^{-t\mathcal P_A}]=-\int_0^t e^{-(t-s)\mathcal P_A}\mathcal C_{\mathcal P} e^{-s\mathcal P_A}\,\dd s$.
Integrating first in $v=t-s$ gives
\begin{equation}
 \int_0^\infty |p|Q e^{-t|p|}X[w,e^{-t\mathcal P_A}]\,\dd t
       =-\mathcal M(R_X \mathcal C_{\mathcal P}).
\end{equation}
For justification we first impose a finite upper spectral cutoff
on $|p|$ on the left. The bound $\|Xe^{-v\mathcal P_A}\|\le C(1+v^{-1/2})$ for
$v>0$ follows from Theorem~\ref{sob} and $0.774|p|\le \mathcal P_A+0.225$.
Together with the exponential decay on $\Ran Q$ it justifies the
interchange of integrals. The contraction property of $\mathcal M$
then permits removal of the cutoff in Hilbert--Schmidt norm.

Since $w$ commutes with $m\beta$, only $\al\cdot A$ contributes
to $[w,\al\cdot A+m\beta]$. The two off-diagonal Dirac blocks of
\begin{equation}
 \int_0^\infty |p|Qe^{-t|p|}
 \big([w,\al\cdot A]e^{-t|D_A|}+(\al\cdot A+m\beta)[w,e^{-t|D_A|}]\big)\,\dd t
\end{equation}
are $\mathcal M(\mathcal C)-\mathcal M(R_{\sig\cdot A}\mathcal C_{\mathcal P})$,
and the diagonal blocks are $\mp m\mathcal M(R_1\mathcal C_{\mathcal P})$.
For either pair of blocks with common absolute square $Y^*Y$,
the sum of the squared norms on $f_i$ is
$\tr Y^*Y\Gamma\le\|Y\|_{\HS}^2$ by \eqref{pauli}.
The triangle inequality and \eqref{hs} thus bound the square root
of the sum for the full operator by
\begin{equation}
 (1/\sqrt2+0.65b+2\chi/7)
 \frac{4\sqrt{1-\chi}\,d}{\sqrt{21}\pi}
 \le(1/\sqrt2+0.65b)\frac{4d}{\sqrt{21}\pi}<0.3792 .
\end{equation}
Here $\sqrt{1-\chi}\le1-\chi/2$ and $1/\sqrt2+0.65b>4/7$.
Taking scalar products with $|p|^{-1}Q\widetilde F_i$ and summing by Schwarz's
inequality proves \eqref{comm}.

\section{The two free spectral subspaces}\label{signsec}
In $\widetilde F_i$ the Coulomb term takes the positive free component into
the negative one. When we square the norm we therefore obtain
a mixed term. For $j\ge3/2$ the free form has a gap, so we can
use the same weight on both components in Schwarz's inequality.
For $j=1/2$ we can reduce the weight on the positive component
by increasing the one on the negative component, whose occupation
is controlled by \eqref{proj}.

We denote the angular momentum projections onto $j=1/2$ and $j\ge3/2$
by $\Pi_{\crit}$ and $\Pi_{\rem}$, respectively. They commute with
$|p|,\al\cdot p,V$. For $\iota=\crit,\rem$ we write $F_{\iota,i}=\Pi_{\iota}F_i$
and $\xi_{\iota,i}=\Pi_{\iota}\xi_i$.
Recall the free radial representation of Section~\ref{qual}.
For fixed $j=l+1/2$ the two upper orbital angular momenta are $l$ and
$l+1$. The isometries $v\mapsto(v,\pm G_0v)/\sqrt2$ give the
diagonal Coulomb kernel $(Q_l+Q_{l+1})/(2\pi)$ in the measure
$\dd k$. Changing the sign on one side of the scalar product
gives instead $\pm(Q_l-Q_{l+1})/(2\pi)$, with the sign determined by
the upper orbital angular momentum. The common argument is
$(k^2+q^2)/(2kq)=\cosh(s-t)$ for $s=\log k$ and $t=\log q$.

We have to estimate the two sums $\Sigma_{a,h}$ in \eqref{maincurrent}
and \eqref{comm}, with $(a,h)=(23/32,0.24)$ and $(1,0)$, respectively.
In one angular state let $X_\pm$ denote the corresponding radial
components of $|p|^{1-a}F_i$ in the two free subspaces. We use the
measure $\dd s$, so the change of variables includes multiplication by
$k^{1/2}$. Since $\al\cdot p$ acts as $\pm |p|$ in the two subspaces and
$\rho=1/k=e^{-s}$, the contribution to $\Sigma_{a,h}$ is
\begin{equation}\label{sign}
 \int_0^\infty\left(
 \left|\frac{X_+}{1+\ell(k)}\right|^2+
 \left|\frac{X_-}{1+\ell(k)}+\mathcal K_a X_+\right|^2
 \right)\frac{\dd s}{(1-h\rho)^{2a}} .
\end{equation}
Here $\mathcal K_a$ represents $\kk |p|^{-a}Q\Pi_-V\Pi_+Q |p|^{a-1}$.
The two half powers in the change of measure turn $k^{-a}q^{a-1}$
into $(k/q)^{1/2-a}$, so the absolute value of its kernel is
\begin{equation}
 \frac{\kk}{2\pi}e^{(1/2-a)(s-t)}(Q_l-Q_{l+1})(\cosh(s-t)).
\end{equation}
By \eqref{radfree} the difference decreases with $l$, so it
suffices to estimate the integral for $l=0$ and $l=1$.

\subsection*{Norm bounds for $\mathcal K_a$}
Schur's test bounds the norm by the integral of the absolute
convolution kernel over the whole line. The extra integration
over the negative half-line is harmless for $j\ge3/2$. For
$j=1/2$ we shall subsequently subtract part of that integral.
In Table~\ref{ker} we use $0.9061$ as an upper bound on $\kk$.

\begin{table}[htbp]
\centering
\caption{Norm bounds for $\mathcal K_a$ in the two angular subspaces.}\label{ker}
\(\displaystyle
\begin{array}{c|cc}
 &a=23/32&a=1\\ \hline
 \crit\ (j=1/2)&0.497\cdot0.9061&(2/3)\cdot0.9061\\
 \rem\ (j\ge3/2)&0.128\cdot0.9061&0.144\cdot0.9061
\end{array}
\)
\end{table}

To derive Table~\ref{ker}, we denote the coefficients in
\eqref{Qseries} by $b_r$. For integers $r\ge1$ we have
\begin{equation}
 b_r=\begin{cases}2/r,& r\text{ odd},\\
 2r/(r^2-1),& r\text{ even}.\end{cases}
\end{equation}
The odd powers of $e^{-|s|}$ occur in $Q_0(\cosh s)$, the even
ones in $Q_1(\cosh s)$. For the first row we integrate the two
series separately. The partial fraction expansion of the tangent gives
\begin{equation}
 \int_{\R} e^{(1/2-a)s}Q_0(\cosh s)\,\dd s
 =\sum_{r\ {\rm odd}}\frac4{r^2-(a-1/2)^2}
 =\frac{\pi\tan(\pi(a-1/2)/2)}{a-1/2}.
\end{equation}
At $a=23/32$ every term in the integral of $Q_1$ increases on
inserting the exponential weight. Keeping just the increase in the
first term gives the lower bound $2+(4/3)(7/32)^2/(4-(7/32)^2)$.
Subtracting this from the integral of $Q_0$ and multiplying by
$\kk/(2\pi)$ gives the first entry. At $a=1$ the integrals of
$Q_0$ and $Q_1$ are $2\pi$ and $2\pi/3$. For the latter we sum over
even $r$ using
\begin{equation}
 \frac{4r^2}{(r^2-1)(r^2-1/4)}
 =\frac{16/3}{r^2-1}-\frac{4/3}{r^2-1/4}.
\end{equation}

For the second row, the weighted integral of $Q_1$ is at most
$2/(1-(a-1/2)^2/4)$, since $r\ge2$ in its series. Evenness and
positivity bound the weighted integral of $Q_2$ from below by its
unweighted value $\pi^2/8$. To obtain this value we use
$Q_2=(3\cosh(s)Q_1-Q_0)/2$ and integrate the series for $Q_1$,
which gives, by partial fractions,
\begin{equation}
 \int_{\R}\cosh(s)Q_1(\cosh s)\,\dd s
 =\sum_{r\ge2,\ r\ {\rm even}}\frac{4r^2}{(r^2-1)^2}
 =\frac{\pi^2}{4}.
\end{equation}

For $j\ge3/2$ we now bound \eqref{sign} by an integral with the
same weight on $|X_+|^2$ and $|X_-|^2$. At $a=23/32$ the part in
addition to the two diagonal squares is bounded by the integral of
\begin{equation}
 0.127|X_-|^2+\left(\frac1{(1-0.24\rho)^{23/16}}+
 \frac1{0.127(1-0.24\rho)^{23/8}(1+\ell(k))^2}\right)
 |\mathcal K_{23/32}X_+|^2 .
\end{equation}
This follows by completing the square in $X_-$. We chose $0.127$
so that the supremum of the parenthesis times the squared norm in
Table~\ref{ker} is at most $0.127$ as well, see \eqref{n:schur}.
At $a=1$ the shift vanishes, and the same argument works with
$0.140$ since $(0.144\cdot0.9061)^2(1+1/0.140)\le0.140$.
Thus the common weight in \eqref{sign} is bounded by
$(1-h\rho)^{-2a}(1+\ell(k))^{-2}$ plus $0.127$ and $0.140$,
respectively.

\subsection*{A separate weight for the negative projection}
For $j=1/2$ the first row of Table~\ref{ker} would lead to too
large a common weight. We return to Schur's test and keep the
dependence of the row and column integrals on the distance from
$s=0$. Let $s_a(0)$ be the whole-line bound in that row and
$s_{1-a}(0)=s_a(0)$ by reflection. On the half-line the row
integral of the absolute kernel is bounded by
\begin{equation}
 s_a(\rho)=s_a(0)-\frac{\kk}{2\pi}\sum_{r=1}^4
       (-1)^{r+1}\frac{b_r\rho^{r+a-1/2}}{r+a-1/2}.
\end{equation}
The column bound $s_{1-a}(\rho)$ follows by replacing $a$ by $1-a$.
To see the subtraction, the part of the integral omitted from
the whole line has difference variable $s-t>s$. In the series
for $Q_0-Q_1$ each odd term paired with the next even term is
nonnegative, so keeping just two pairs gives a lower bound on
the omitted part.

We can assign a smaller weight to the positive component if we
allow a larger one on the negative component. To see the choice
involved, put $v=\mathcal K_a X_+$ and take $\lambda_a$ so large
that $\lambda_a(1-h\rho)^{2a}>s_a(\rho)$ throughout $[0,1]$.
Completing the square in $X_-$ gives
\begin{equation}
 \frac{|X_-/(1+\ell(k))+v|^2}{(1-h\rho)^{2a}}
 \le \frac{\lambda_a |X_-|^2}
 {(1+\ell(k))^2(\lambda_a(1-h\rho)^{2a}-s_a)}
 +\frac{\lambda_a}{s_a}|v|^2 .
\end{equation}
By Schwarz's inequality in each row and integration in the column,
the last term contributes at most $\int_0^\infty\lambda_a s_{1-a}
|X_+|^2\,\dd s$. Increasing $\lambda_a$ increases this cost while
decreasing the coefficient of $|X_-|^2$. We use
$\lambda_{23/32}=0.65$ and $\lambda_1=0.92$, which satisfy the
required positivity by \eqref{n:schur}. After subtracting the common
weight, the excess on the negative component is bounded by
\begin{equation}\label{sd}
 Y_a=\left(
 \frac{s_a}{(1+\ell(k))^2(1-h\rho)^{2a}
                   (\lambda_a(1-h\rho)^{2a}-s_a)}
 -\lambda_a s_{1-a}\right)_+ .
\end{equation}
Thus for $j=1/2$ the upper bound on \eqref{sign} is
\begin{equation}\label{sign2}
 \int_0^\infty\left[
 \left(\frac1{(1-h\rho)^{2a}(1+\ell(k))^2}+\lambda_a s_{1-a}\right)
 (|X_+|^2+|X_-|^2)+Y_a|X_-|^2\right]\dd s .
\end{equation}
Only the last term distinguishes the two signs. Here we can
use $f_i\in\Ran\Lambda_A$, since \eqref{proj} then expresses
$\Pi_-F_i$ in terms of the vector potential and the mass.

\section{Occupation of the negative free subspace}\label{occ}
To estimate the last term of \eqref{sign2}, we first ask how much
of the magnetic positive subspace can lie in the free negative
subspace at $j=1/2$. In \eqref{proj} the vector potential gives a
Hilbert--Schmidt operator after restriction to these angular
momenta. The mass, being constant in space, requires a different
argument. We keep part of its contribution as a multiple of
$\sum_i\|F_i\|^2$. This is where we shall use the fraction of the
weight saved in \eqref{massshare}.

\begin{lemma}\label{defect}
Let $W$ be a nonnegative measurable weight vanishing for $k<1$,
with $k^{-9/16}W(k)$ bounded for $k\ge1$. Then
\begin{equation}\label{generaldefect}
\begin{aligned}
 \sum_i\|W(|p|)^{1/2}\Pi_{\crit}\Pi_-F_i\|^2
 &\le \frac{4d^2}{\pi^2}\int_1^\infty k^{-2}w(k)^2 W(k)\,\dd k\\
 &\quad+\frac{4\chi}{49}\left(\sup_{k\ge1}\frac{W(k)}{k^{9/16}}\right)
 \left[\frac{32e^{-9/32}}{23}\left(\sum_i\|F_i\|^2\right)^{1/2}
       +\frac{4d\sqrt{1-\chi}}{\sqrt{21}\pi}\right]^2 .
\end{aligned}
\end{equation}
\end{lemma}
\begin{proof}
On four-spinors we write
$\mathcal R_X=\int_0^\infty Qe^{-t|p|}X e^{-t|D_A|}\,\dd t$,
so that \eqref{proj} becomes
$\Pi_-F_i=w\Pi_-(\mathcal R_{\al\cdot A}+m\beta\mathcal R_1)f_i$.
For $0<\chi<1$ we separate the two terms by applying
$\|u+v\|^2\le\|u\|^2/(1-\chi)+\|v\|^2/\chi$.
This choice cancels the factor $1-\chi$ in the bound on
$\|B\|_2^2$ and leaves $m^2/\chi=4\chi/49$ for the mass.
At either endpoint the term with zero denominator vanishes
before division, so we retain only the other term.

\smallskip\noindent\emph{The vector potential.}
Before division by $1-\chi$ we bound the sum over the orbitals
by $\|W(|p|)^{1/2}w\Pi_{\crit}\Pi_-\mathcal R_{\al\cdot A}\|_{\HS}^2$,
using $\gamma\le1$. For fixed output momentum $k>1$ the integral
over $t$ places $(k+|D_A|)^{-1}$ to the right of $\al\cdot A$. Let $\psi_{k,l,\mu}$ be the generalized negative
free eigenvector at $j=1/2$, normalized in $\dd k$, with upper
orbital angular momentum $l=0,1$ and magnetic quantum number
$\mu=\pm1/2$. The squared norm of the corresponding linear
functional before multiplication by the weight is
\begin{equation}
 \|(k+|D_A|)^{-1}(\al\cdot A)\psi_{k,l,\mu}\|^2
 \le k^{-2}\|A\psi_{k,l,\mu}\|^2 .
\end{equation}

The inverse radial Fourier transform contributes the factor
$\sqrt{2/\pi}\,k j_l(kr)$ up to a constant phase, where $j_l$
is the spherical Bessel function. Each negative four-spinor
contains the orbital angular momenta zero and one with equal
weights. The sum of the squared norms of the two normalized
spinor spherical harmonics for given $l$ is constant by rotation
invariance and hence equals $2/(4\pi)$. Using $tj_0(t)=\sin t$
and $tj_1(t)=\sin(t)/t-\cos t$, we obtain
\begin{equation}
\begin{aligned}
 \sum_{l=0}^1\sum_{\mu=\pm1/2}\|A\psi_{k,l,\mu}\|^2
 &=\frac1{\pi^2}\int_{\R^3}f(k|x|)\frac{|A(x)|^2}{|x|^2}\,\dd x,\\
 f(t)&=\sin^2 t+\left(\frac{\sin t}{t}-\cos t\right)^2 .
\end{aligned}
\end{equation}
A pointwise upper bound on $f$ would worsen the Hardy constant.
The primitive, however, has precisely the bound we need, since
\begin{equation}
 f(t)=1-\frac{\dd}{\dd t}\frac{\sin^2 t}{t},\qquad
 \int_0^r f(ku)\,\dd u
   =r\left(1-\frac{\sin^2(kr)}{(kr)^2}\right)\in[0,r].
\end{equation}
For a smooth compactly supported vector potential we integrate by
parts on each ray, suppressing the angular variable. This gives
\begin{align}
 \int_0^\infty f(kr)|A|^2\,\dd r
 &=-2\int_0^\infty r\left(1-\frac{\sin^2(kr)}{(kr)^2}\right)
 A\cdot\partial_r A\,\dd r\\
 &\le2\|A\|_{L^2(\dd r)}\|r\partial_r A\|_{L^2(\dd r)}
 \le4\int_0^\infty r^2|\partial_r A|^2\,\dd r .
\end{align}
For the last step we apply the same argument with primitive $r$,
which gives Hardy's inequality. Integration over the sphere and
approximation in the gradient norm yield, in Coulomb gauge,
\begin{equation}\label{hardy}
 \int_{\R^3}f(k|x|)\frac{|A(x)|^2}{|x|^2}\,\dd x
 \le4\|\partial_r A\|_2^2\le4\|\nabla A\|_2^2=4\|B\|_2^2 .
\end{equation}
This also justifies the integration over semigroup time.
First test against smooth radial functions supported on a compact
subinterval of $k>1$. The uniform bound on $\|A\psi_{k,l,\mu}\|$
and the decay of $e^{-tk}$ permit interchange of the integrals.
We can then integrate the squared norms against $w(k)^2W(k)\,\dd k$
on the whole half-line $k>1$. By \eqref{sc}, division by
$1-\chi$ gives the first term of \eqref{generaldefect}.

\smallskip\noindent\emph{The mass.}
To retain the cutoff on the input orbital we write
$w\mathcal R_1 f_i=\mathcal R_1 F_i+[w,\mathcal R_1]f_i$.
Since $\Pi_{\crit}$, $\Pi_-$ and $\beta$ are contractions commuting
with $W(|p|)$, we may omit them and estimate both terms with the
weight $|p|^{9/32}$ after taking out the square root of the supremum
in \eqref{generaldefect}. For the first term the spectral theorem gives
\begin{equation}
 \|\,|p|^{9/32}\mathcal R_1\|\le\int_0^\infty
 \sup_{k\ge1}k^{9/32} e^{-tk}\,\dd t
 =\frac{32}{23}e^{-9/32},
\end{equation}
where the maximizing momentum is $\max(1,9/(32t))$.
For the commutator, the two Dirac blocks are identical, so
\eqref{pauli} bounds the sum of the squared norms on $f_i$ by
the squared Hilbert--Schmidt norm of a single block. On two-spinors,
Duhamel's formula from Section~\ref{commsec} gives
\begin{equation}
 |p|^{9/32}[w,R_1]=-|p|^{-23/32}\mathcal M(R_1\mathcal C_{\mathcal P}).
\end{equation}
The negative power acts on $\Ran Q$, and both $\mathcal M$ and
$R_1$ are contractions in their respective norms. Hence \eqref{hs}
bounds this Hilbert--Schmidt norm by $4d\sqrt{1-\chi}/(\sqrt{21}\pi)$.
The triangle inequality for the family of orbitals gives the
second term of \eqref{generaldefect}.
\end{proof}

\smallskip\noindent\emph{Application to the two sums.}
The weight $Y_a$ in \eqref{sign2} acts on $|p|^{1-a}F_i$. Returning
to $F_i$ introduces the factor $k^{2-2a}$, so for
$\tau_0 \Sigma_{23/32,0.24}+\tau_1 \Sigma_{1,0}$ we take
\begin{equation}
 W(k)=\tau_0 k^{9/16}Y_{23/32}(1/k)+\tau_1Y_1(1/k)
 \quad(k\ge1),\qquad W(k)=0\quad(k<1).
\end{equation}
The substitution $z=k^{-1/32}$ changes the integral in
\eqref{generaldefect} to one over a finite interval,
\begin{align}
 I_*&=\int_1^\infty k^{-2}w(k)^2 W(k)\,\dd k\notag\\
 &=32\int_0^1(1-z^{128})^2
   (\tau_0 z^{13}Y_{23/32}(z^{32})+\tau_1 z^{31}Y_1(z^{32}))\,\dd z
 <0.562 .\label{bessel}
\end{align}
The same subdivision gives $W(k)\le0.36k^{9/16}$ by
\eqref{n:negative}. To compare the mass term with the weight
$V_{\rm cross}(\rho)\ge0.29384\rho$, we use
$(u+v)^2\le1.2u^2+6v^2$ in \eqref{generaldefect}. Since
$(32/23)e^{-9/32}<1.06$ and $4d/(\sqrt{21}\pi)<0.409$,
the coefficient of $\chi\sum_i\|F_i\|^2$ is at most
$(4/49)\,0.36\cdot1.2\cdot1.06^2<0.29384/7$.
The remaining term is at most $(4/49)\,0.36\cdot6\cdot0.409^2
\chi(1-\chi)<0.0074$. Adding the magnetic term now gives
\begin{equation}\label{deficit}
 \sum_i\|W(|p|)^{1/2}\Pi_{\crit}\Pi_-F_i\|^2
 \le0.500+\frac{\chi}{7}\sum_i\br{\xi_i}{V_{\rm cross}(|p|^{-1})\xi_i},
\end{equation}
since $4d^2\cdot0.562/\pi^2+0.0074<0.500$.

\section{The error in localizing the Coulomb potential}\label{cut}
The Hilbert--Schmidt estimate in Section~\ref{qual} suffices for
small fields. To reach the physical coupling we must reduce the
norm in the critical channels. The kernel of $K_V$ vanishes if
both momenta are below one. When just one is below one, the
leading term is a product of two functions, one of each momentum.
We can therefore keep this term in the radial form at the cost of
one scalar moment per channel, leaving a much smaller remainder.

At $j=1/2$ we now use $l$ for the orbital angular momentum on
one Dirac block, so $n=l+1$ is either $1$ or $2$. By
\eqref{radfree} the kernel of $\kk K_V$ in radial measure $\dd k$ is
$(\kk/\pi)(1-w(k)w(q)-\ell(k)\ell(q))$ times
\begin{equation}
 Q_{n-1}((y+y^{-1})/2)=\sum_{i\ge0} b_{n+2i}y^{n+2i},
 \qquad y=\frac{\min(k,q)}{\max(k,q)}<1 .
\end{equation}
For $k>1>q$ the first term thus contributes $\varphi_n(k)q^n$, with
\begin{equation}
 \varphi_n(k)=(\kk/\pi)b_n(1-\ell(k))k^{-n}\one_{k>1}.
\end{equation}
We would like to use the same moment for $q>1$. For fixed $q>1$
and $k\to\infty$ the cutoff factor tends to $1-w(q)=q^{-4}$,
whereas the first term in the Legendre series is $b_n(q/k)^n$.
This suggests extending $q^n$ by a multiple of $q^{n-4}$. We put
\begin{equation}
 \psi_n(q)=q^n\one_{q<1}+\upsilon_n q^{n-4}\one_{q>1},\qquad
 (\upsilon_1,\upsilon_2)=(0.88,0.59).
\end{equation}
The two coefficients approximate the least squares minimizers
computed below. In each critical channel, for each magnetic quantum
number and on each Dirac block, we retain the operator
$\mathcal T=|\varphi_n\rangle\langle\psi_n|+
|\psi_n\rangle\langle\varphi_n|$ and set $\mathcal T=0$ elsewhere.

\begin{lemma}\label{hilbert}
For any $g_{\crit},g_{\rem}>0$,
\begin{equation}
 |\tr(\kk K_V-\mathcal T)\gamma|
 \le\sum_{\iota\in\{\crit,\rem\}}g_{\iota}\sum_i\|F_{\iota,i}\|^2
       +\frac{0.00596}{g_{\crit}}+\frac{0.03622}{g_{\rem}} .
\end{equation}
\end{lemma}
\begin{proof}
Recall the decomposition $\kk K_V=w\mathcal L+\mathcal L^*w$
on two-spinors from Section~\ref{qual}. The kernel of $\mathcal L$
is supported on $k>q$, $k>1$. To subtract $\mathcal T$ while
keeping the factor $w$ next to the orbitals, we subtract
$(\varphi_n/w)\otimes\psi_n$ from each critical channel of $\mathcal L$
on the \emph{whole} rectangle $k>1$, $q>0$, extending $\varphi_n/w$
by zero for $k\le1$. The resulting operator $\mathcal L'$ satisfies
\begin{equation}
 \kk K_V-\mathcal T=w\mathcal L'+(\mathcal L')^*w
\end{equation}
on each Dirac block.

For $q>1$ this amounts to approximating the radial kernel
$\mathcal L_n$ by a multiple of $(\varphi_n/w)\otimes q^{n-4}$.
Since $\int_1^\infty q^{2n-8}\,\dd q=1/(7-2n)$, orthogonal
projection in the Hilbert--Schmidt scalar product gives the
minimizing coefficient
\begin{equation}
 \frac{(7-2n)\displaystyle\int_1^\infty\!\!\int_1^\infty
   \mathcal L_n(k,q)\,\frac{\varphi_n(k)}{w(k)}q^{n-4}\,\dd q\,\dd k}
 {\displaystyle\int_1^\infty |\varphi_n(k)/w(k)|^2\,\dd k} .
\end{equation}
Numerical quadrature gives approximately $0.88023$ and $0.58900$.
Only the bounds \eqref{n:hs} for the rounded choices of $\upsilon_n$
enter the proof.

\begin{table}[htbp]
\centering
\caption{Upper bounds on the squared Hilbert--Schmidt norms
after subtraction, by input momentum.}\label{tableHS}
\(\displaystyle
\begin{array}{c|cc}
 \|\Pi_{\iota}\mathcal L'\one_{|p|\in I}\|_{\HS}^2
  & I=(0,1)&I=(1,\infty)\\ \hline
 \iota=\crit&0.000586&0.005366\\
 \iota=\rem&0.019712&0.016504
\end{array}
\)
\end{table}

Table~\ref{tableHS} includes both magnetic quantum numbers in
the first row. To see why these bounds suffice, we use
\eqref{pauli} and Schwarz's inequality to bound the absolute trace by
\begin{equation}
 2\sum_{\iota\in\{\crit,\rem\}}\|\Pi_{\iota}w\Gamma^{1/2}\|_{\HS}
                   \|\Pi_{\iota}\mathcal L'\Gamma^{1/2}\|_{\HS} .
\end{equation}
The first squared norm is $\sum_i\|F_{\iota,i}\|^2$, and the second
is at most $\|\Pi_{\iota}\mathcal L'\|_{\HS}^2$ since $\Gamma\le1$.
Thus $2uv\le g_{\iota}u^2+v^2/g_{\iota}$ gives the lemma, as the row
sums are $0.005952<0.00596$ and $0.036216<0.03622$.

\smallskip\noindent\emph{Input momentum below one.}
For the second row we subtract the contributions of the two original
critical channels from the full squared norm in \eqref{measure}.
For $q<1$, or
$y<\rho=1/k$, the quotient in \eqref{measure} is
$R_0(\rho)=(1-\rho^4)/(1+\sqrt{2\rho^4-\rho^8})$. In the first
row the subtraction removes just the power $b_n y^n$ of the
Legendre series. Thus integration in $y$ reduces both entries of
the first column to moments of $R_0^2$. Appendix~\ref{arithmetic}
derives \eqref{locmoments} and bounds these moments.

\smallskip\noindent\emph{Input momentum above one.}
For $k>q>1$ we put $t=1/q$, $y=q/k$, so that
$\dd k\,\dd q=t^{-3}y^{-2}\,\dd t\,\dd y$. Since
$w(k)-w(q)=t^4(1-y^4)$, the identity \eqref{cutdiff} shows
how the cutoff cancels the singularity at $y=1$,
\begin{equation}
 \frac{1-w(k)w(q)-\ell(k)\ell(q)}{w(k)}
 =t^4(1-y^2)R(t,y),\qquad
 R(t,y)=(1+y^2)\frac{1-\frac{\ell(k)}{\ell(q)}\frac{w(q)}{w(k)}}
                         {1+\frac{\ell(k)}{\ell(q)}} .
\end{equation}
In particular $0\le R(t,y)\le1$, because $y^2\le\ell(k)/\ell(q)\le1$
and $w(q)/w(k)\le1$. We absorb $1-y^2$ into the Legendre series
by writing
\begin{equation}\label{telescoping}
 \widetilde Q_{n-1}(y)=(1-y^2)\sum_{i\ge0}b_{n+2i}y^{2i}
 =b_n-\sum_{i\ge0}(b_{n+2i}-b_{n+2i+2})y^{2i+2}.
\end{equation}
This function decreases, since all the subtracted coefficients
are positive. The critical squared norm for $q>1$ becomes
\begin{align}
 2(\kk/\pi)^2\sum_{n=1}^2\bigg(&\int_0^1\!\!\int_0^1
 t^5y^{2n-2}\big(R(t,y)\widetilde Q_{n-1}(y)-\upsilon_n b_n R_0(ty)\big)^2\,\dd t\,\dd y
 \notag\\
 &+\frac{\upsilon_n^2 b_n^2}{7-2n}\int_0^1 R_0(\rho)^2 \rho^5\,\dd\rho\bigg).
 \label{hh}
\end{align}
The second integral comes from $q>k>1$, where only the subtracted
product remains. Integrating $q^{2n-8}$ from $k$ to infinity
gives $k^{2n-7}/(7-2n)$. For the remaining angular momenta we subtract
the critical terms with $\upsilon_n=0$ from \eqref{measure} restricted
to $q>1$. This gives
\begin{equation}
 (\kk/\pi)^2\int_0^1\!\!\int_0^1 t^5 R(t,y)^2
 \big(8-2\widetilde Q_0(y)^2-2y^2\widetilde Q_1(y)^2\big)\,\dd t\,\dd y .
\end{equation}
The parenthesis is nonnegative since it represents the omitted
sum of squared angular coefficients. All integrands are now bounded
on the unit square, so the upper sums in \eqref{n:hs} give the
second column and complete the proof.
\end{proof}

\section{The remaining quadratic form}\label{remaining}
We now collect the terms that must be paid for each occupied orbital.
To express them in terms of $\xi_i=|p|^{1/2}F_i$, recall that
$X_\pm$ in \eqref{sign} represent the two components of
$|p|^{1-a}F_i$. Thus each weight in \eqref{sign2} acquires a factor
$\rho^{2a-1}$, with $\rho=1/k$. Similarly,
$(1-\ell)f_i=w(1+\ell)^{-1}F_i$ gives the weight
$\rho w(k)^2/(1+\ell(k))^2$. The parts $1-\chi/7$ and $\chi/7$
of $V_{\rm cross}$ in \eqref{maincurrent} and \eqref{deficit}
together give the full weight.

The angular subspaces differ only in the two Schur estimates and
in the price of localization. By Lemma~\ref{hilbert}, increasing
$g_\iota$ reduces the constant loss but adds $g_\iota\rho$ to the
attraction. We can afford more attraction for $j\ge3/2$, since the
free form there is strictly positive relative to the kinetic energy.
We take
\begin{equation}
 g_{\crit}=0.033,\qquad g_{\rem}=0.160 .
\end{equation}
With the common terms in the first line and the two angular subspaces
in the same order as in Table~\ref{ker}, the weights are
\begin{equation}\label{radialweights}
\begin{aligned}
 \begin{pmatrix}V_{\crit}(\rho)\\V_{\rem}(\rho)\end{pmatrix}
 &=\left[V_{\rm cross}(\rho)+
 \frac{\tau_0\rho^{7/16}(1-0.24\rho)^{-23/16}
             +\rho(0.11465\,w(k)^2+\tau_1)}
      {(1+\ell(k))^2}\right]\begin{pmatrix}1\\1\end{pmatrix}\\
 &\quad+\tau_0\rho^{7/16}
              \begin{pmatrix}0.65\,s_{9/32}(\rho)\\0.127\end{pmatrix}
       +\rho\left[\tau_1\begin{pmatrix}0.92\,s_0(\rho)\\0.140\end{pmatrix}
              +\begin{pmatrix}g_{\crit}\\g_{\rem}\end{pmatrix}\right].
\end{aligned}
\end{equation}
Inserting \eqref{low}, \eqref{maincurrent}, \eqref{comm}, the estimates
of Sections~\ref{signsec} and~\ref{occ} and Lemma~\ref{hilbert} in
\eqref{split} now gives \eqref{outlinebound} with
\begin{equation}\label{radial}
 \mathfrak q_{\rm rad}=\mathfrak q(F)-\sum_{\iota\in\{\crit,\rem\}}\sum_i
 \br{\xi_{\iota,i}}{V_{\iota}(|p|^{-1})\xi_{\iota,i}}-\tr\mathcal T\gamma .
\end{equation}
Both weights decay as $O(e^{-7s/16})$ in $s=\log k$. We first
show that only the lowest angular momentum can contribute a loss.

\subsection*{The higher angular momenta}
After the change to $s=\log k$ the absolute kernel of the
subtracted part of $\mathfrak q$ in the variables $\xi_{\rem,i}$ is bounded
by $\kk(Q_1+Q_2)/(2\pi)$ evaluated at $\cosh(s-t)$, since the
$Q_l$ in \eqref{radfree} decrease with $l$.
By $2|f(s)f(t)|\le |f(s)|^2+|f(t)|^2$ it suffices to integrate
the kernel in one variable. Over the whole line this would leave
$1-(\kk/\pi)(2+\pi^2/8)/2>0.533$. Since $F_i$ vanishes for $k<1$,
we can add back the integral over $t<0$. Keeping powers through
degree $17$ in the omitted integral gives the lower multiplier
\begin{equation}
 q_*(\rho)=0.533+\frac{\kk}{2\pi}\sum_{r=2}^{17}\frac{\rho^r}{r}
 \begin{cases}
 2r/(r^2-1),&r\ \text{even},\\
 2(r^2-1)/(r(r^2-4)),&r\ \text{odd}.
 \end{cases}
\end{equation}
The even powers come from $Q_1$. For the odd powers in
$Q_2=(3\cosh(s)Q_1-Q_0)/2$ the term of degree one cancels and
$3(b_{r-1}+b_{r+1})/4-1/r$ gives the coefficient above.
All coefficients from degree two onwards are positive. The comparison \eqref{n:radial} gives $V_{\rem}<q_*$ on $[0,1]$. Since
$\mathcal T$ vanishes here, the higher angular momenta contribute
a nonnegative quantity to $\mathfrak q_{\rm rad}$.

\section{Counting negative eigenvalues for $j=1/2$}\label{count}
We need lower bounds on a few eigenvalues. A finite-dimensional
trial space alone would give bounds in the opposite direction.
We therefore allow arbitrary variations between consecutive
points of a subdivision. Once we have bounded their contribution
from below, we can count the negative eigenvalues of a finite
matrix. This gives an upper bound on the number of levels below
any prescribed energy $-\nu\le0$.

As in Section~\ref{qual}, let $u(k)$ denote a radial component
of an original orbital, with $\|u\|^2=\int_0^\infty|u(k)|^2\,\dd k$.
For $s=\log k>0$ we write $\rho=e^{-s}$ and $f(s)=k w(k)u(k)$,
extending $f$ by zero to the negative half-line. Since $G_0$
interchanges the two orbital angular momenta, the free form
\eqref{freeform} is the same for both. In the notation $n=l+1$
of Section~\ref{cut}, \eqref{radial} thus gives the radial form
\begin{equation}\label{oneform}
 \mathfrak b_n[u]=\mathfrak q_0[f]-\int_0^\infty V_{\crit}(e^{-s})|f(s)|^2\,\dd s
       -2\re\big(\br{u}{\varphi_n}\br{\psi_n}{u}\big),\qquad n=1,2 ,
\end{equation}
for either magnetic quantum number and either Dirac block.
We count levels with multiplicity in the variational sense.
That is, we seek the largest dimension of a subspace on which
$\mathfrak b_n[u]+\nu\|u\|^2<0$ for every nonzero $u$.
This definition requires no choice of a self-adjoint realization
of the form.

\subsection*{The Fourier multiplier in logarithmic momentum}
By \eqref{diff} the Fourier multiplier of the critical form
vanishes at frequency zero. To obtain an explicit lower bound,
let $z\ge0$ be the square of the frequency. Since
$\int_{\R}e^{-r|s|}\cos(\sqrt z\,s)\,\dd s=2r/(r^2+z)$,
the series \eqref{Qseries} gives the Fourier multiplier of
$\mathfrak q_0$ as
\begin{equation}
 \sum_{r\ge1}d_r\frac{z}{r^2+z},\qquad
 d_r=\frac{8}{\pi^2+4}
 \begin{cases}
 r^{-2},&r\text{ odd},\\
 (r^2-1)^{-1},&r\text{ even}.
 \end{cases}
\end{equation}
Here $d_r$ is the integral of the $r$th exponential in $K_0$.
These integrals sum to one, so termwise transformation is justified.

The multiplier grows linearly in $z$ near zero and tends to
one at infinity. We therefore want to control a derivative at
low frequencies and the function itself at high frequencies.
Since the first summand is a multiple of $z/(1+z)$, we use
the resolvent of the one-dimensional Laplacian to separate them.
Writing
\begin{equation}
 G=(1-\partial_s^2)^{-1}f=\tfrac12 e^{-|\cdot|}*f ,
\end{equation}
we claim that
\begin{equation}\label{tangent}
 \mathfrak q_0[f]\ge c_0\|f-G\|_2^2+c_1\|G'\|_2^2,\qquad
 (c_0,c_1)=(0.703,0.633).
\end{equation}
We need $c_0>\sup V_{\crit}$ in order to minimize in $f$,
while a large $c_1$ limits the number of negative eigenvalues.
To see how the two constants can be chosen, divide the multiplier
inequality by $z/(1+z)^2$ and use continuity at zero. This gives
the equivalent condition
\begin{equation}\label{affinetan}
 \sum_{r\ge1}d_r\,\frac{(1+z)^2}{r^2+z}\ge c_0 z+c_1
 \qquad(z\ge0).
\end{equation}
Since the second derivative of $(1+z)^2/(r^2+z)$ is
$2(r^2-1)^2/(r^2+z)^3$, each tangent gives a global lower bound.
At $z=0.3$ the sum of the first twenty weighted tangents already
has the required slope and intercept by \eqref{n:tangent}, and
the omitted summands are nonnegative.

\subsection*{Why only finitely many levels can contribute}
Before keeping track of the individual levels, we explain why
the height and the decay of the potential in \eqref{n:radial}
suffice for finiteness. Write $v(s)=V_{\crit}(e^{-s})$.
Since $\sup v<c_0$, completion of a square gives
\begin{equation}\label{short}
 c_0|f-G|^2-v|f|^2\ge
 -\frac{c_0 v}{c_0-v}|G|^2 .
\end{equation}
The new potential still decays exponentially and thus has finite
first moment. To use this fact, impose temporarily the two linear
conditions $G(0)=0$ and $\br{\psi_n}{u}=0$. The second removes
the last term in \eqref{oneform}, while the first allows us to
write $G(s)=\int_0^sG'(t)\,\dd t$. The operator
\begin{equation}
 g\longmapsto\sqrt{\frac{c_0 v(s)}{c_0-v(s)}}\int_0^s g(t)\,\dd t
\end{equation}
on $L^2(0,\infty)$ is Hilbert--Schmidt, with squared norm in that
class equal to $\int_0^\infty s c_0 v(s)/(c_0-v(s))\,\dd s$.
Consequently only finitely many of its singular values exceed
$\sqrt{c_1}$. By \eqref{tangent} and \eqref{short}, their number
bounds the number of negative eigenvalues under the two conditions.
Removing the conditions can add at most two.

To bound the depth of the levels in the original radial norm,
choose $S$ large. For $s>S$ we have
$v(s)\le C e^{-7S/32}e^{-7s/32}$, so \eqref{absorb} with $\delta=7/32$
absorbs this part of the attraction. On $[0,S]$ we have
$\int_0^S|f|^2\,\dd s\le e^S\|u\|^2$, and the two functions
$\varphi_n,\psi_n$ are square integrable. This proves semiboundedness.
For explicit bounds we now keep both the boundary value and the
moment, and repeat the minimization with the shift $\nu$.

\subsection*{One scalar moment for the two momentum regions}
The last term in \eqref{oneform} couples the two regions through
$\br{\psi_n}{u}$. We normalize this moment by the reciprocal
of $\int_0^1k^{2n}\,\dd k$, so that the part below one gives
the coefficient of the orthogonal projection onto $k^n$ in
$L^2(0,1)$. Thus we put
\begin{equation}
 \mathfrak m=(2n+1)\br{\psi_n}{u},\qquad
 -2\re\big(\br{u}{\varphi_n}\br{\psi_n}{u}\big)
 =-2\re\int_0^\infty\frac{\varphi_n(k)}{(2n+1)w(k)}\,
        \overline f\,\mathfrak m\,\dd s .
\end{equation}
The contribution to $\mathfrak m$ from $k>1$ is known in terms
of $f$. Subtracting it leaves the projection coefficient below
one, and hence for $\nu\ge0$
\begin{align}
 \nu\int_0^1 |u(k)|^2\,\dd k
 &\ge\frac{\nu}{2n+1}\left|\mathfrak m-(2n+1)\upsilon_n
        \int_0^\infty \rho^{4-n} f/w(k)\,\dd s\right|^2\\
 &\ge\frac{\nu\theta(2-\theta)}{2n+1}|\mathfrak m|^2
  -2\nu\theta\upsilon_n\re\left(\overline{\mathfrak m}
        \int_0^\infty \rho^{4-n} f/w(k)\,\dd s\right).
\end{align}
The first bound still contains the square of an integral.
To be able to minimize pointwise in $f$, we used in the second
line the tangent to the squared modulus at $\theta\mathfrak m$.
As $\theta$ increases from zero to one, we retain more of the
positive term in $|\mathfrak m|^2$ but also increase the mixed
term. We therefore choose $\theta$ separately for each shift.

\subsection*{Minimizing in the radial function}
For $k>1$ the shift contributes
$\nu\int_0^\infty \rho|f/w(k)|^2\,\dd s$.
On any given interval in $s>0$ we take an upper bound
$V_*<0.613<c_0$ for $v$ as in \eqref{n:radial}. Combining
\eqref{tangent} with the preceding estimates, we find that the
terms involving $f$ at each point are bounded below by
\begin{equation}
 d_0\left|\frac{f}{w(k)}\right|^2-
 2\re\left(\frac{\overline f}{w(k)}
       (c_0w(k)G+t_0\mathfrak m)\right),\qquad
 \begin{aligned}
 d_0&=(c_0-V_*)w(k)^2+\nu\rho,\\
 t_0&=\frac{\varphi_n(k)}{2n+1}+\nu\theta\upsilon_n\rho^{4-n}.
 \end{aligned}
\end{equation}
Since $d_0>0$, the minimum is
$-|c_0w(k)G+t_0\mathfrak m|^2/d_0$.
Adding $c_1|G'|^2+c_0|G|^2$ and dividing by $c_1$ leaves
\begin{equation}\label{intpot}
 |G'|^2-\begin{pmatrix}\overline G&\overline{\mathfrak m}\end{pmatrix}
   \vmat\begin{pmatrix}G\\\mathfrak m\end{pmatrix},
 \qquad
 \vmat=\frac{1}{c_1d_0}
 \begin{pmatrix}
 c_0^2 w(k)^2-c_0 d_0& c_0w(k)t_0\\
 c_0w(k)t_0&t_0^2
 \end{pmatrix}.
\end{equation}
Although we treated $f$ and $G$ as independent in taking this
minimum, the bound holds in particular for $G=(1-\partial_s^2)^{-1}f$.
For $\nu>0$ the denominator stays positive up to $s=0$.
For $\nu=0$ we first cancel $w(k)^2$, using
$\varphi_n(k)/w(k)=(\kk/\pi)b_n R_0(\rho)\rho^n$.

We need a constant upper bound on $\vmat$ as a quadratic form
on each interval. For the diagonal entries we take upper bounds,
whereas for the mixed entry we use the midpoint of an enclosing
interval. Adding half its length to both diagonal bounds compensates
for the uncertainty in the mixed entry by
$2|\overline G\mathfrak m|\le |G|^2+|\mathfrak m|^2$.
We keep the notation $\vmat$ for the resulting matrix.

\subsection*{Elimination of the boundary values}
We divide $[0,12]$ into intervals of length $\delta_s=1/1600$.
Once we have counted the negative eigenvalues arising from the
preceding intervals, we need only the form in $G$ at the current endpoint
and in the moment $\mathfrak m$. We denote its matrix by $\bmat$.
At the initial endpoint $s=0$ the form receives two contributions.
Since $f$ vanishes for $s<0$, the resolvent gives
$G(s)=e^sG(0)$ there, so integration of $c_0|G|^2/c_1+|G'|^2$
over the negative half-line gives $(c_0+c_1)|G(0)|^2/(2c_1)$.
The tangent estimate for $k<1$ supplies the other diagonal entry.
Thus we start with
\begin{equation}\label{bstart}
 \bmat=\begin{pmatrix}
 (c_0+c_1)/(2c_1)&0\\0&\nu\theta(2-\theta)/(c_1(2n+1))
 \end{pmatrix}.
\end{equation}
To pass from one endpoint to the next, we write $G=G_1+G_2$ on
the interval, where $G_1$ is the linear interpolant and $G_2$
vanishes at both endpoints. Since the two derivatives are orthogonal,
the Poincar\'e inequality with zero boundary values and $\pi^2>9$
give, by completion of a square,
\begin{equation}\label{interp}
 \int\left(|G_2'|^2-\vmat_{11}|G_2|^2
 -2\re\big(\overline{G_2}(\vmat_{11}G_1+\vmat_{12}\mathfrak m)\big)\right)\dd s
 \ge -\frac{\|\vmat_{11}G_1+\vmat_{12}\mathfrak m\|_2^2}
               {9/\delta_s^2-\vmat_{11}} .
\end{equation}
The denominator is positive by \eqref{n:count}. This subtraction
accounts for all variations between endpoints, which is why the
bound remains valid for arbitrary $G$.

Integrating the linear function and its square and adding the
preceding boundary form gives a form in the left and right endpoint
values and $\mathfrak m$. We denote its matrix in this order by
$\bnext$. Completing the square in the left endpoint separates a
square with coefficient $\bnext_{11}$ and leaves a new two by two
matrix $\bmat$. We count one negative eigenvalue whenever
$\bnext_{11}<0$. Appendix~\ref{arithmetic} gives the entries in
\eqref{cell} and the new matrix in \eqref{update}. A lower bound
at any step suffices, since decreasing a form can only increase
the count.

\subsection*{The infinite interval in logarithmic momentum}
Beyond $s=12$ the attraction is so small that we need only
deduct two numbers from the diagonal of the last boundary form.
To see this, we return to the estimate before minimization in $f$.
For all six choices in Table~\ref{indices} we have
$\nu\theta\upsilon_n\le3$, so $R_0(\rho)\le1$ gives, for $s\ge12$,
\begin{equation}
 \frac{t_0}{\rho w(k)}
 \le \frac{2\kk}{3\pi}+\frac{3e^{-12}}{1-e^{-48}}<0.2 .
\end{equation}
Using $2|f\mathfrak m|\le |f|^2+|\mathfrak m|^2$ therefore costs
at most $0.2e^{-12}/c_1$ in $\bmat_{22}$ if we increase $v$ by
$0.2\rho$. We may drop the positive high momentum shift here.
By \eqref{n:tail} the enlarged potential is at most
$0.0013e^{-7(s-12)/16}$, so \eqref{short} leaves at most
\begin{equation}
 \frac{0.0013c_0}{c_1(c_0-0.0013)}\,e^{-7t/16}|G(12+t)|^2,\qquad
 t=s-12,
\end{equation}
to be paid for by the derivative and the boundary value.
To bound the cost at the endpoint, we apply Schwarz's inequality
to $G(12+t)=G(12)+\int_{12}^{12+t}G'(s)\,\dd s$, with a weight
chosen just large enough for \eqref{n:tail}. This gives
\begin{equation}
 |G(12+t)|^2\le (1/0.00476+t)
 \left(0.00476|G(12)|^2+\int_{12}^\infty |G'|^2\,\dd s\right).
\end{equation}
Integration and \eqref{n:tail} show that the expression in
parentheses suffices. Thus we subtract $0.00476$ from $\bmat_{11}$
and $0.000002>0.2e^{-12}/c_1$ from $\bmat_{22}$.

\subsection*{From the number of eigenvalues to the trace}
To finish the count, we complete the square in the last boundary
form and add the number of negative coefficients among $\bmat_{11}$
and $\bmat_{22}-\bmat_{12}^2/\bmat_{11}$. This gives an upper
bound on the number of eigenvalues below $-\nu$. In fact the map
from $u$ to the boundary values of $G$ and the moment $\mathfrak m$
is injective on every strictly negative subspace, since any vector
in the kernel has nonnegative form. Each completion of a square is
an invertible change of variables.

The count at $\nu=0$ already shows that each radial form has at
most two negative eigenvalues. To bound their sum we therefore
seek the smallest shifts for which the count drops to one and
then to zero. For each shift we varied $\theta$ to reduce the
loss in the tangent inequality. The rounded choices in
Table~\ref{indices} suffice by \eqref{n:count}. At $\nu=0$ the
tangent term vanishes for every $\theta$.

\begin{table}[htbp]
\centering
\caption{Upper bounds on the number of eigenvalues below $-\nu$.
Each column gives one choice of the shift and the tangent parameter.}\label{indices}
\(\displaystyle
\begin{array}{c|ccc|ccc}
 &\multicolumn{3}{c|}{n=1}&\multicolumn{3}{c}{n=2}\\ \hline
 \nu&0&0.141&1.892&0&0.069&1.837\\
 \theta&\text{arbitrary}&0.464&0.431&\text{arbitrary}&0.37&0.047\\
 \text{count at most}&2&1&0&2&1&0
 \end{array}
\)
\end{table}

For a finite family of orbitals we restrict \eqref{oneform} to the
span of the corresponding radial components of both Dirac blocks
and both magnetic quantum numbers, separately for each $n$.
Restriction cannot increase the number of negative eigenvalues.
In the first channel the two eigenvalues in increasing order are
bounded below by $-1.892$ and $-0.141$, respectively, whenever
present. In the second channel the bounds are $-1.837$ and
$-0.069$. By \eqref{pauli}, each radial eigenvector can be
occupied at most once per magnetic quantum number across the
two Dirac blocks. Since Section~\ref{remaining} gives a nonnegative
contribution from the higher angular momenta, we conclude that
\begin{equation}
 \mathfrak q_{\rm rad}\ge -2(1.892+0.141+1.837+0.069)=-7.878 .
\end{equation}

\subsection*{Conclusion of the proof of Theorem~\ref{main}}
We can now evaluate \eqref{outlinebound}. Table~\ref{costtable}
orders the losses by size. About $68\%$ of the total comes from the
lowest angular momentum, where the effect of the principal cross
term enters through the positions of the negative eigenvalues.

\begin{table}[htbp]
\centering
\caption{Contributions to the lower bound, in scaled units.
The entries in the second column are upper bounds.}\label{costtable}
\small
\begin{tabular}{@{}lrcl@{}}
\hline
Term & Loss & Section & Origin of the loss\\
\hline
Critical channel & $7.8780$ & \ref{count} & At most two levels per radial form, each twice\\
Low momenta $L_{\rm low}$ & $1.6970$ & \ref{scale} & Truncated Coulomb potential and its remainder\\
Commutators $L_{\rm comm}$ & $1.1061$ & \ref{commsec} & $0.3792^2/\tau_1$ from moving $w$\\
Negative component $L_{\rm neg}$ & $0.5000$ & \ref{occ} & Magnetic projection and the mass term\\
Localization $L_{\rm loc}$ & $0.4070$ & \ref{cut} & $0.00596/g_{\crit}+0.03622/g_{\rem}$\\
\hline
\end{tabular}
\end{table}

Using the expressions in the last column before rounding, as in
\eqref{n:balance}, gives in scaled units
\begin{equation}\label{balance}
 \tr(|D_A|-\kk V)\gamma
 \ge-7.878-L_{\rm low}-L_{\rm comm}-L_{\rm neg}-L_{\rm loc}
 >-11.589>-11.60.
\end{equation}
On returning to the original units, the field energy at $\alpha=1/135$
covers the magnetic contribution provided the loss in scaled units
does not exceed $135d^2/(8\pi)>11.607$.
Thus the margin exceeds $0.018$ before rounding to $11.60$ and
$0.007$ afterwards. The bounds on $c_J$ and on the second row of
Table~\ref{bern} are close to their respective limits. In contrast,
$V_{\crit}<0.613$ leaves more than $0.09$ in the comparison with
$c_0=0.703$. For the higher angular momenta \eqref{n:radial} gives
a gap of at least $0.001$. These margins concern the estimates in
the proof. The eigenvalue bounds are one-sided.

The approximation at the end of the proof of
Proposition~\ref{qualitative} extends the bound $-11.60$ from
\eqref{trials} to all density matrices in Theorem~\ref{main}.
Returning to the original units gives $-11.60R$, which by
\eqref{unit} is exactly the right side of \eqref{result}.
If $m=0$ and $B=0$ we let $R$ decrease to zero.
\hfill$\square$

\subsection{How much does the Coulomb gauge inequality gain?}\label{ordinary}
Keeping the perturbation bound $b=0.340452$ fixed makes the comparison
particularly simple. With the ordinary Sobolev inequalities we can
use $d_{\rm S}=1.3099$ in place of $d=1.47$ in \eqref{unit}, since
$d_{\rm S}\sqrt{2/(3\pi^2)}<b$. The radial forms and all six
eigenvalue counts stay the same.

The prefactor in \eqref{hs} decreases in the ratio $d_{\rm S}/d$,
so the loss in \eqref{comm} decreases in the squared ratio.
The constant loss in \eqref{deficit} scales in the same way, since
its magnetic part contains $d^2$ explicitly and $0.0074$ comes from
squaring a bound proportional to $d$. The mass term multiplying
$V_{\rm cross}$ stays unchanged. Finally, \eqref{low} saves
$0.058\eta(d^2-d_{\rm S}^2)$. The total loss is then below
$11.237$ by \eqref{n:ordinary}, but we must divide it by the smaller
$d_{\rm S}^2$. With all other choices fixed this proves stability
for $\alpha\le1/165$. Theorem~\ref{sob} lets us admit a larger
field at the same perturbation bound and so reach the physical value.

\subsection{A refinement using the inequality of Read and Schulz}
The middle step of the dimensional reduction in \eqref{LT} requires
a one-dimensional estimate for an operator-valued potential.
Read and Schulz \cite[Section~2, pp.~7--8, (2.1)]{RS} prove precisely
this estimate. For a strongly measurable family of nonnegative
compact self-adjoint operators $\mathcal V(t)$ on a separable Hilbert
space $\mathcal H$, with finite right side, it reads
\begin{equation}\label{readschulz}
 \tr_{L^2(\R;\mathcal H)}
 \big(-\partial_t^2\otimes1-\mathcal V(t)\big)_-
 \le\frac{4}{3\sqrt3\,\pi}\int_{\R}\tr_{\mathcal H}
             \mathcal V(t)^{3/2}\,\dd t .
\end{equation}
To apply \eqref{readschulz}, fix $x_1$ and remove the second
component of the vector potential by a gauge transformation.
Denote the remaining third component in this gauge by $A'_3$.
Then $t=x_2$ and $\mathcal H=L^2(\R,\mathbb C^2)$ in the variable $x_3$.
The potential in the second step of \eqref{LT} is
\begin{equation}\label{lastpotential}
 \mathcal V(x_2)=
 \big((-\mathrm{i}\partial_3+A'_3)^2\otimes1-(V_{\rm mat})_+\big)_- .
\end{equation}
For smooth compactly supported data this family is strongly measurable.
At each fixed $x_2$ the third component can in turn be removed
by a unitary transformation on $\mathcal H$. The inequality of
Laptev and Weidl \cite{LW} for moment $3/2$ now gives compactness
and integrability of the trace in \eqref{readschulz}. The approximation
used for \eqref{LT} again gives the bound for general data.

Since $L^{\rm cl}_{1,1}=2/(3\pi)$, the factor $1.456$ is replaced by
$2/\sqrt3$. Thus the constant in \eqref{LT} becomes
$1/(8\sqrt3\,\pi)<0.023$. Taking $r=1.056$ in \eqref{low} with
$0.046$ in place of $0.058$ reduces the loss at low momenta to
less than $1.448$. By \eqref{n:refinement} the total is then below
$11.34$, so Theorem~\ref{main} holds with $39.69$ and $11.34/1.47^2$
in place of $40.6$ and $c_B$, respectively. This extends
Corollary~\ref{atom} to $\alpha\le1/132$. We gave the proof for
$\alpha\le1/135$ separately to make the result at the physical
coupling independent of this recent preprint.

\subsection{The estimate needed for binding energies}
The proof gives slightly more than a lower bound. By giving up
a little in the constant, we can retain a positive multiple of the
occupation at large momenta. This is the only extra information
from the radial calculation needed in the next section.

\begin{proposition}\label{strengthened}
Under the assumptions of Theorem~\ref{main}, let
$R\ge7m/2+\|B\|_2^2/1.47^2$, $R>0$. Then
\begin{equation}\label{spare}
 \tr(|D_A|-\kk V)\gamma\ge 0.016R\,\tr w_R^2\gamma-11.79R,
 \qquad w_R=(1-R^4/|p|^4)_+ .
\end{equation}
\end{proposition}
\begin{proof}
Dilating by $R$ gives \eqref{sc}. In Lemma~\ref{hilbert} use
$g_{\iota}-0.016$ in place of $g_{\iota}$ for $\iota=\crit,\rem$. In scaled units the
change in the orbital terms is exactly
\begin{equation}
 -\sum_{\iota,i}(g_{\iota}-0.016)\|F_{\iota,i}\|^2
 =-\sum_{\iota,i}g_{\iota}\|F_{\iota,i}\|^2+0.016\,\tr w^2\gamma .
\end{equation}
The first sum on the right is the one already included in
\eqref{radialweights}. Thus all six counts apply without change.
The denominators $g_{\crit}=0.033$ and $g_{\rem}=0.160$
in the last row of Table~\ref{costtable} become
$0.017,0.144$, so the sum is below $11.79$ by \eqref{n:sums}.
Reversing the dilation proves the assertion.
\end{proof}

\section{Comparison of finite binding energy sums}\label{sumproof}
\emph{Proof of Theorem~\ref{sums}.}
The sum grows with $N$ because of the many weakly bound electrons.
Even a small relative error in their kinetic energy could therefore
produce an unbounded error in the sum. We shall keep the coefficient
$1/2$ of the Schr\"odinger kinetic energy at mass one and estimate the
error in terms of $U^2$. The extra power of $U$ is decisive. Near the
nucleus we can bound the number of electrons independently of $N$,
whereas far away $U^2$ decays fast enough to make the contributions
from successive annuli summable.

We may take $m=1$, since the dilation $x\mapsto mx$ replaces $U(x)$
and $A(x)$ by $m^{-1}U(x/m)$ and $m^{-1}A(x/m)$ and divides both
energies and $\|B\|_2^2$ by $m$. We also assume $\kappa>0$, as
otherwise both binding energy sums vanish. Apart from the bounds
\eqref{roughsum} and \eqref{spare} and the block identity
\eqref{pauli}, we need only the ordinary Sobolev estimate
$\|Au\|\le C\|B\|_2\|\,|p|^{1/2}u\|$ for the magnetic field.

\subsection*{How much charge can a Schr\"odinger trial put near the nucleus?}
For a two-spinor density matrix $\omega$ admissible in \eqref{sumS},
let $\varrho_\omega$ be its density. Since comparison with the
hydrogenic potential makes the supremum in \eqref{sumS} finite,
we can measure how far $\omega$ falls short of it by
\begin{equation}\label{lossS}
 \delta=S_N^{\rm S}(U)+\tr(p^2/2-U)\omega\ge0.
\end{equation}
We need two estimates, one with sublinear growth in $\delta$ away
from the nucleus and one which retains the dependence on $\kappa$
throughout space,
\begin{equation}\label{massS}
 \int_{|x|\ge1} V^2\varrho_\omega\le C(1+\delta)^{3/5},\qquad
 \int V^2\varrho_\omega\le C(\kappa^2+\delta).
\end{equation}

The key observation is that removing the electrons in a ball can
improve the trial value by at most $\delta$. To estimate the charge
$\mathcal N_\omega(r)=\int_{|x|\le r}\varrho_\omega$ for $r\ge1$,
we take smooth real functions $\varphi,\psi$ with $\varphi^2+\psi^2=1$,
$\varphi=1$ on the ball of radius $r$, $\varphi=0$ outside the ball
of radius $2r$, and gradients bounded by $C/r$. Since the exterior
matrix $\psi\omega\psi$ is admissible, the IMS formula gives
\begin{equation}
 \tfrac12\tr p^2\varphi\omega\varphi
 \le\delta+\int U\varphi^2\varrho_\omega+Cr^{-2}\mathcal N_\omega(2r).
\end{equation}
By the kinetic Lieb--Thirring inequality \cite{LTkin},
$\int(\varphi^2\varrho_\omega)^{5/3}\le C\tr p^2\varphi\omega\varphi$.
Since $U\le V$, Young's inequality thus bounds the potential term by
$\frac14\tr p^2\varphi\omega\varphi+C\int_{|x|\le2r}V^{5/2}$.
The last integral is proportional to $r^{1/2}$, so H\"older's
inequality on the inner ball yields
\begin{equation}\label{localS}
 r^{-2}\mathcal N_\omega(r)^{5/3}\le C\tr p^2\varphi\omega\varphi
 \le C\big(\delta+r^{1/2}+r^{-2}\mathcal N_\omega(2r)\big).
\end{equation}
To see why the charge grows at most as $r^{3/2}$, divide by
$r^{1/2}$ and take the supremum over $r\ge1$. The supremum of
$r^{-3/2}\mathcal N_\omega(r)$ is finite since $\tr\omega\le N$,
and its $5/3$ power is bounded by $C(1+\delta)$ plus a constant
times the supremum itself. Thus
$\mathcal N_\omega(r)\le Cr^{3/2}(1+\delta)^{3/5}$, so the annulus
$r\le |x|\le2r$ contributes at most $Cr^{-1/2}(1+\delta)^{3/5}$
to the first integral in \eqref{massS}. Summation over $r=1,2,4,\dots$
proves the first estimate.

On the unit ball Hardy's inequality and \eqref{localS} give the
bound $4\tr p^2\varphi\omega\varphi\le C(1+\delta)$ for $r=1$.
This proves a global bound $C(1+\delta)$ whenever $0\le U\le V$.
To recover the factor $\kappa^2$ we apply this bound to
$\kappa^{-2}U(x/\kappa)\le V(x)$ and the correspondingly dilated
trial. Both $\delta$ and the integral of $V^2$ against the density
are then divided by $\kappa^2$, which proves the second estimate.

\subsection*{A trial state without a magnetic field}
For the lower bound we place $\omega$ in the upper diagonal block
and project onto the positive spectral subspace of $D_{A=0}$.
Thus $\gamma=\Lambda_{A=0}\operatorname{diag}(\omega,0)\Lambda_{A=0}$
is admissible in \eqref{sumD}. Since $|D_{A=0}|=\sqrt{1+p^2}$
commutes with this projection, the identity
$p^2/2=\sqrt{1+p^2}-1+(\sqrt{1+p^2}-1)^2/2$ shows that we save at
least $\|(\sqrt{1+p^2}-1)\sqrt\omega\|_{\HS}^2/2$ in kinetic energy.

To estimate the loss in potential energy we retain only the upper
block. The upper diagonal block of $\Lambda_{A=0}$ is
$(1+(1+p^2)^{-1/2})/2$, so its difference from the identity is
$-(\sqrt{1+p^2}-1)/(2\sqrt{1+p^2})$. Expanding about the identity
and dropping a nonnegative square gives
\begin{equation}
 \tr U\omega-\tr U\gamma\le
 \|U\sqrt\omega\|_{\HS}\,\|(\sqrt{1+p^2}-1)\sqrt\omega\|_{\HS}.
\end{equation}
Completing the square with the kinetic energy saved above leaves
a loss of at most $\|U\sqrt\omega\|_{\HS}^2/2$, which is bounded by
$C\kappa^2(\kappa^2+\delta)$ by \eqref{massS}. Letting $\delta$
tend to zero proves the first inequality of \eqref{comparison},
while the middle one follows by taking $A=0$.

\subsection*{Removing high energies at critical coupling}
For the upper bound we need only consider four-spinor trials
$\gamma$ in \eqref{sumD} that give a nonnegative contribution
after subtraction of the field energy. Thus
\begin{equation}\label{trialfield}
 \tr(1+U-|D_A|)\gamma\ge \zeta \|B\|_2^2,\qquad
 \zeta \ge c_B+\varepsilon N .
\end{equation}
The extra term $\varepsilon N$ now gives the required bound on the field.
By \eqref{roughsum}, $\varepsilon N\|B\|_2^2\le N+40.6$, so the field
norm is bounded independently of $N$. In particular the graph norms
of $D_A$ and $|p|+1$ are uniformly equivalent by the Sobolev estimate.

To discard states of high energy we must account for their rest
energy and for the attraction between the low and high energy
components of each orbital. Even at critical coupling we can do
both by using the positive term in \eqref{spare}. We choose
$R\ge250$ depending only on $\varepsilon$ so that
$R\ge7/2+\|B\|_2^2/1.47^2$ for every field in \eqref{trialfield}.
Since $|p|\ell_R$ is bounded for $\ell_R=(1-w_R^2)^{1/2}$, the graph
norm estimate gives $\|D_A\ell_R\|\le C_\varepsilon$. Thus for
$\Pi_{\rm low}=\one_{[1,E_*)}(|D_A|)$ we can choose $E_*\ge6$
large enough that
\begin{equation}
 \|\ell_R(1-\Pi_{\rm low})\|=\|(1-\Pi_{\rm low})\ell_R\|
 \le\|D_A\ell_R\|/E_*\le1/2 .
\end{equation}
On the complementary subspace the first term in \eqref{spare}
therefore gives at least $0.016R(1-1/4)\ge3$ per electron.

The constant $11.79R$ in \eqref{spare} would spoil the order
$\kappa^4$ at small coupling. In that case, however, Hardy's
inequality and the graph norm estimate give $V^2\le C_\varepsilon D_A^2$
as forms, since $|D_A|\ge1$. Taking square roots shows that
$|D_A|-U\ge |D_A|/2$ when $\kappa\le\kappa_0(\varepsilon)$ for some
$\kappa_0(\varepsilon)>0$. For larger $\kappa$ we have
$11.79R\le 11.79R\,\kappa^4/\kappa_0(\varepsilon)^4$.

We now write $\Xi=\Pi_{\rm low}\sqrt\gamma$ and
$\Xi_{>}=(1-\Pi_{\rm low})\sqrt\gamma$. Since $\Pi_{\rm low}$
commutes with $\Lambda_A$, we have $\Xi_{>}\Xi_{>}^*\le\Lambda_A$.
The two bounds just proved and $E_*\ge6$ therefore give
\begin{equation}
 \tr(|D_A|-U)\Xi_{>}\Xi_{>}^*\ge3\|\Xi_{>}\|_{\HS}^2-C_\varepsilon\kappa^4 .
\end{equation}
The kinetic cross term vanishes by spectral orthogonality, whereas
the mixed potential term is at most
$\|\Xi_{>}\|_{\HS}^2+\|U\Xi\|_{\HS}^2$. Thus, writing $\varrho_\Xi$
for the density of $\Xi\Xi^*$, we obtain
\begin{equation}\label{boundF}
 \tr(1+U-|D_A|)\gamma
 \le\int (U+U^2)\varrho_\Xi-\tr(|D_A|-1)\Xi\Xi^*+C_\varepsilon\kappa^4 .
\end{equation}

\subsection*{Size of the magnetic field}
To estimate $U^2$ near the nucleus we first show that the energy
cutoff implies $\varrho_\Xi\le C_\varepsilon$. In Coulomb gauge,
\begin{equation}
 D_A^2=1+p^2+2A\cdot p+|A|^2+\operatorname{diag}(\sig\cdot B,\sig\cdot B).
\end{equation}
The last three terms are infinitesimally bounded with respect to $p^2$,
uniformly for the fields under consideration, by H\"older's inequality
and the interpolation estimates
\begin{equation}
 \|\nabla u\|_3+\|u\|_\infty\le C\|\Delta u\|_2^{3/4}\|u\|_2^{1/4},
 \qquad \|u\|_6\le C\|\Delta u\|_2^{1/2}\|u\|_2^{1/2}.
\end{equation}
For $u\in H^2$ the same estimates and $\nabla A\in L^2$ imply
$Au\in H^1$, hence $D_Au\in H^1$. Thus the self-adjoint operator
on $H^2$ given by the right side is a restriction of $D_A^2$ and
therefore agrees with it. We conclude that
$\|(1+p^2)\Pi_{\rm low}\|\le C_\varepsilon$. Taking adjoints and
squaring yields $\Xi\Xi^*\le\Pi_{\rm low}\le C_\varepsilon(1+p^2)^{-2}$.
Localizing this inequality to any bounded measurable set and taking
traces gives the density bound since $(1+|\mathbf k|^2)^{-2}$ is
integrable in momentum space.

We next estimate the ordinary kinetic energy. Sobolev's and Schwarz's
inequalities give $\|A\Xi\|_{\HS}^2\le C\|B\|_2^2 N^{1/2}\|p\Xi\|_{\HS}$.
Since $(\al\cdot(p+A))^2=D_A^2-1$ and $|D_A|<E_*$ on the range
of $\Xi$, we can estimate $\|p\Xi\|_{\HS}$ by the sum of
$\|\al\cdot(p+A)\Xi\|_{\HS}$ and $\|A\Xi\|_{\HS}$. Squaring and using
the uniform field bound from \eqref{trialfield} gives
\begin{equation}\label{controlF}
 \|p\Xi\|_{\HS}^2\le C_\varepsilon\tr(|D_A|-1)\Xi\Xi^*+C\|B\|_2^4N
 \le C_\varepsilon\big(\tr(|D_A|-1)\Xi\Xi^*+N\|B\|_2^2\big).
\end{equation}
On the unit ball $\int U^2\varrho_\Xi\le C_\varepsilon\kappa^2$,
whereas outside we have $U^2\le U$. To estimate the remaining
attraction we fill the hydrogenic shells of $t p^2-2\kappa V$
with four spin components. This gives, for any $t>0$,
\begin{equation}
 2\kappa\int V\varrho_\Xi
 \le t\|p\Xi\|_{\HS}^2+Ct^{-1}\kappa^2 N^{1/3}.
\end{equation}
Combining \eqref{trialfield} and \eqref{boundF} leaves
$\tr(|D_A|-1)\Xi\Xi^*+\varepsilon N\|B\|_2^2$ on the left.
By \eqref{controlF} we can therefore absorb $t\|p\Xi\|_{\HS}^2$
by taking $t$ sufficiently small depending only on $\varepsilon$.
Using \eqref{controlF} once more gives
\begin{equation}\label{sizeF}
 \|p\Xi\|_{\HS}^2+\tr(|D_A|-1)\Xi\Xi^*+N\|B\|_2^2\le C_\varepsilon\kappa^2 N^{1/3},
 \qquad \|B\|_2\le C_\varepsilon\kappa N^{-1/3}.
\end{equation}

\subsection*{Recovering the coefficient $1/2$}
We now use the identity $|D_A|-1=(\al\cdot(p+A))^2/(|D_A|+1)$.
At the bottom of the spectrum the denominator equals two. To keep
this coefficient in the kinetic energy we put
$\Xi_{\rm S}=2(|D_A|+1)^{-1}\Xi$. Substitution gives
\begin{equation}\label{exactkin}
 \tr(|D_A|-1)\Xi\Xi^*=\tfrac12\|\al\cdot(p+A)\Xi_{\rm S}\|_{\HS}^2+
                      \|(|D_A|+1)^{1/2}(\Xi-\Xi_{\rm S})\|_{\HS}^2 .
\end{equation}
The last square controls the error caused by replacing $\Xi$ by
$\Xi_{\rm S}$ in the potential. For the Schr\"odinger trial $\omega$
we take the sum of the two diagonal blocks of $\Xi_{\rm S}\Xi_{\rm S}^*$.
Since $2(|D_A|+1)^{-1}$ is a contraction commuting with $\Lambda_A$,
we have $\Xi_{\rm S}\Xi_{\rm S}^*\le\Lambda_A$ and hence $\omega\le1$
by \eqref{pauli}. Moreover $\tr\omega=\|\Xi_{\rm S}\|_{\HS}^2\le N$.
The proof of \eqref{controlF} applies to $\Xi_{\rm S}$ as well,
so $\tr p^2\omega=\|p\Xi_{\rm S}\|_{\HS}^2\le C_\varepsilon\kappa^2N^{1/3}$
by \eqref{sizeF}. Thus $\omega$ is admissible in \eqref{sumS}.

Interpolation between $L^1$ and $L^{5/3}$ and the kinetic
Lieb--Thirring inequality give
\begin{equation}
 \|\varrho_\omega\|_{3/2}\le C N^{1/6}\|p\Xi_{\rm S}\|_{\HS}
 \le C_\varepsilon\kappa N^{1/3}.
\end{equation}
Expanding the first square in \eqref{exactkin} and dropping the
nonnegative term quadratic in $A$, we recover $\tfrac12\tr p^2\omega$
up to a cross term bounded in absolute value by
\begin{equation}\label{magerror}
 \|p\Xi_{\rm S}\|_{\HS}\|A\Xi_{\rm S}\|_{\HS}
 \le C\|p\Xi_{\rm S}\|_{\HS}\|B\|_2\|\varrho_\omega\|_{3/2}^{1/2}
 \le C_\varepsilon\kappa^{3/2}N^{1/3}\|B\|_2 .
\end{equation}
We keep the factor $\|B\|_2$ because the entire field energy is
still available. So far we have used \eqref{trialfield} only to
restrict the class of trials.

\subsection*{The error in the potential}
Expanding $\Xi_{\rm S}=\Xi-(\Xi-\Xi_{\rm S})$ and using Schwarz's
inequality gives
\begin{equation}
 \tr U\Xi\Xi^*\le\tr U\omega+\|\Xi-\Xi_{\rm S}\|_{\HS}^2+\|U\Xi\|_{\HS}^2 .
\end{equation}
Since $|D_A|+1\ge2$, at least $\|\Xi-\Xi_{\rm S}\|_{\HS}^2$
of the last square in \eqref{exactkin} remains. In addition the
Schr\"odinger trial falls short of its supremum by $\delta$ in
\eqref{lossS}. Together these two terms must absorb both occurrences
of $\|U\Xi\|_{\HS}^2$, one above and one in \eqref{boundF}. Writing
$\delta_*=\delta+\|\Xi-\Xi_{\rm S}\|_{\HS}^2$, we shall prove
\begin{equation}\label{twocosts}
 \|V\Xi\|_{\HS}^2\le C_\varepsilon(\kappa^2+\delta_*^{3/5}).
\end{equation}

When $\delta_*\le1$, we use $\Xi=\Xi_{\rm S}+(\Xi-\Xi_{\rm S})$
and the second estimate in \eqref{massS}. Since $\Xi-\Xi_{\rm S}$
belongs to the low energy subspace, Hardy's inequality gives
\begin{equation}
 \|V\Xi\|_{\HS}^2\le 2\int V^2\varrho_\omega+
          8\|p\Pi_{\rm low}\|^2\|\Xi-\Xi_{\rm S}\|_{\HS}^2\le C_\varepsilon(\kappa^2+\delta_*).
\end{equation}
For $\delta_*>1$ we need sublinear growth, so we estimate the error
outside a ball of radius $r$ by $2\delta_*/r^2$. Taking
$r=\delta_*^{1/5}$ makes this term of the same order as the first
bound in \eqref{massS}, while the density estimate on the ball costs
only $C_\varepsilon r$. Thus
\begin{equation}
 \|V\Xi\|_{\HS}^2\le C_\varepsilon r+
   2\int_{|x|\ge1} V^2\varrho_\omega+2\delta_*/r^2\le C_\varepsilon\delta_*^{3/5}.
\end{equation}
This proves \eqref{twocosts} in both cases. Young's inequality with
exponents $5/3$ and $5/2$ now gives
\begin{equation}
 2\|U\Xi\|_{\HS}^2\le C_\varepsilon\kappa^2(\kappa^2+\delta_*^{3/5})
 \le \delta_*+C'_\varepsilon(\kappa^4+\kappa^5).
\end{equation}
Combining \eqref{boundF}, \eqref{exactkin} and \eqref{magerror},
and using $\kappa\le1$, we conclude that
\begin{align}
 \tr(1+U-|D_A|)\gamma-\zeta \|B\|_2^2
 &\le S_N^{\rm S}(U)+C_\varepsilon\kappa^4+
        C_\varepsilon\kappa^{3/2}N^{1/3}\|B\|_2-\zeta \|B\|_2^2 \notag\\
 &\le S_N^{\rm S}(U)+C'_\varepsilon
             \left(\kappa^4+\frac{\kappa^3N^{2/3}}{\zeta}\right).
\end{align}
In the last step we completed the square in $\|B\|_2$. Since trials
excluded by \eqref{trialfield} give a nonpositive left side,
taking the supremum proves \eqref{comparison} at mass one.
Undoing the dilation restores the factor $m$. \hfill$\square$

\appendix

\begingroup
\setlength{\abovedisplayskip}{5pt plus 2pt minus 1pt}
\setlength{\belowdisplayskip}{5pt plus 2pt minus 1pt}
\setlength{\abovedisplayshortskip}{1pt}
\setlength{\belowdisplayshortskip}{4pt}
\setlength{\intextsep}{6pt}
\section{The Sobolev inequality for divergence-free fields}\label{sobsec}
Let $S_1$ be the best constant in $\|f\|_6\le S_1\|\nabla f\|_2$ on
$\R^3$. For a real vector field $A\in L^6(\R^3,\R^3)$ with
$\nabla A\in L^2$ and $\operatorname{div} A=0$, we shall prove
\begin{equation}\label{div}
 \|A\|_6^6\le\tfrac12 S_1^6\|\nabla A\|_2^6 .
\end{equation}
If the field points mostly in one direction, the divergence condition
limits its variation in that direction. To use this observation we
apply the scalar inequality to each component $v\cdot A$ in a system
of coordinates adapted to its derivatives. Only then do we average
over all unit vectors $v$.

\begin{proof}[Proof of \eqref{sobA}]
We may assume $\|\nabla A\|_2=1$. Let $\mathsf G_v$ be the Gram matrix
in $L^2$ of the three derivatives of $v\cdot A$. To give the three
principal directions equal weight, we apply the scalar inequality to
$(v\cdot A)((\mathsf G_v+\varepsilon I)^{-1/2}x)$. Changing variables back gives
\begin{equation}
 \|v\cdot A\|_6^6\le S_1^6\det(\mathsf G_v+\varepsilon I)
  \big(\tr\mathsf G_v(\mathsf G_v+\varepsilon I)^{-1}\big)^3
 \le 27 S_1^6\det(\mathsf G_v+\varepsilon I).
\end{equation}
Letting $\varepsilon\downarrow0$ also covers singular matrices.
For the normalized spherical average over unit vectors $v$ we write
$\sphavg{f}=(4\pi)^{-1}\int_{\mathbb S^2} f(v)\,\dd\omega(v)$,
where $\dd\omega$ denotes surface measure. Since
$\sphavg{|v\cdot A|^6}=|A|^6/7$, it suffices to show
$7\cdot27\,\sphavg{\det\mathsf G_v}\le1/2$.

\smallskip\noindent\emph{Directions of the Fourier modes.}
The divergence condition says that each Fourier mode is perpendicular
to its wave vector. We record the direction $\theta$ of the wave vector
and the direction $u$ of the real or imaginary part of the mode by
a probability measure on orthogonal pairs of unit vectors. For bounded
measurable $f$ we put
\begin{equation}
 \int f(\theta,u)\,\dd\mu(\theta,u)=
 \sum_{g=\Re\widehat A,\,\Im\widehat A}
 \int_{\R^3} f\left(\frac{\mathbf k}{|\mathbf k|},
                    \frac{g(\mathbf k)}{|g(\mathbf k)|}\right)
             |\mathbf k|^2|g(\mathbf k)|^2\,\dd\mathbf k .
\end{equation}
We omit terms of zero weight. The unitary Fourier transform of $A$
is only needed off the origin, where it is determined by the transforms
of its $L^2$ derivatives. Plancherel's theorem gives the normalization
and, on taking the trace of the Gram matrix,
\begin{equation}
 \mathsf G_v=\int (v\cdot u)^2\theta\theta^{\rm t}\,\dd\mu,\qquad
 \tr\mathsf G_v=v^{\rm t}\mathsf C v,\qquad
 \mathsf C=\int uu^{\rm t}\,\dd\mu,\qquad \tr\mathsf C=1 .
\end{equation}
Choose a unit eigenvector $e$ for the largest eigenvalue $\lambda$
of $\mathsf C$. The derivative along $e$ contributes
\begin{equation}
 e^{\rm t}\mathsf G_v e=v^{\rm t}\mathsf C_e v,\qquad
 \mathsf C_e=\int(\theta\cdot e)^2 uu^{\rm t}\,\dd\mu .
\end{equation}
Since $(\theta\cdot e)^2\le1-(u\cdot e)^2$ and
$\int(u\cdot e)u\,\dd\mu=\lambda e$, Schwarz's inequality gives
\begin{equation}
 \tr\mathsf C_e\le1-\lambda,\qquad
 0\le\mathsf C_e\le\mathsf C-\lambda^2ee^{\rm t},\qquad
 0\le e^{\rm t}\mathsf C_e e\le\lambda(1-\lambda).
\end{equation}

\smallskip\noindent\emph{Scalar products of directional derivatives.}
The arithmetic--geometric mean inequality for the eigenvalues of
a nonnegative $3\times3$ matrix $\mathsf G$ loses information about
the scalar products of the derivative along $e$ with the two transverse
derivatives. We retain part of this information by using
\begin{equation}
 27\det\mathsf G\le(\tr\mathsf G)^3
       -4(\tr\mathsf G)|(I-ee^{\rm t})\mathsf G e|^2 .
\end{equation}
The coefficient four cannot be increased. Take the projection onto a
direction at angle $\pi/4$ to $e$, for which the squared norm is $1/4$.
To prove the inequality, normalize the trace to one and order the
eigenvalues $\lambda_1\ge\lambda_2\ge\lambda_3$. Subtracting
$(\lambda_1+\lambda_3)I/2$ leaves the transverse component unchanged
and bounds its length by $(\lambda_1-\lambda_3)/2$. Thus it suffices that
\begin{equation}
 1-(\lambda_1-\lambda_3)^2-27\lambda_1\lambda_2\lambda_3
 =2\lambda_2-\lambda_2^2-(27\lambda_2-4)\lambda_1\lambda_3\ge0 .
\end{equation}
Only $27\lambda_2>4$ needs checking. In this case
$4\lambda_1\lambda_3\le(1-\lambda_2)^2$ bounds the right side from
below by $(1-3\lambda_2)^2(4-3\lambda_2)/4$.

When $\lambda$ is large, $\tr\mathsf C_e$ is small, so that we can
give the derivative along $e$ more weight at little cost in the trace.
For $t\ge0$ we therefore take
\begin{equation}
 \mathsf G=(I+t ee^{\rm t})^{1/2}\mathsf G_v(I+t ee^{\rm t})^{1/2},
 \qquad \det\mathsf G=(1+t)\det\mathsf G_v,\qquad
 \tr\mathsf G=v^{\rm t}(\mathsf C+t\mathsf C_e)v .
\end{equation}
The squared transverse component also acquires a factor $1+t$.
To bound its contribution from below we choose $e$ as the first
coordinate direction and write $v=v_1 e+v_\perp$, similarly for $\theta,u$.
Since $\theta_\perp\cdot u_\perp=-\theta_1u_1$, the spherical moment
$\sphavg{v_1^4v_2^2}=1/35$ gives
\begin{equation}
 \sphavg{v_1^3 v_\perp\cdot\mathsf G_v e}
 =\tfrac2{35}\int\theta_1u_1(\theta_\perp\cdot u_\perp)\,\dd\mu
 =-\tfrac2{35}\,e^{\rm t}\mathsf C_e e .
\end{equation}
Only the mixed term in $(v\cdot u)^2$ survives the average.
Schwarz's inequality with $\sphavg{v_1^4|v_\perp|^2}=2/35$
now bounds $\sphavg{v_1^2 |(I-ee^{\rm t})\mathsf G_v e|^2}$
from below by $\frac2{35}(e^{\rm t}\mathsf C_e e)^2$.
Using $\tr\mathsf G\ge\lambda v_1^2$ in the subtracted term, we obtain
\begin{equation}\label{angular}
 7\cdot27\,\sphavg{\det\mathsf G_v}
 \le \frac{7\sphavg{(v^{\rm t}(\mathsf C+t\mathsf C_e)v)^3}}{1+t}
     -\tfrac85\lambda(e^{\rm t}\mathsf C_e e)^2 .
\end{equation}

\smallskip\noindent\emph{Choosing the stretch.}
Suppose $\mathsf C+t\mathsf C_e$ has trace at most $z$ and norm at
most $h\in[z/2,z]$. The numerator in \eqref{angular} is a symmetric,
increasing convex function of the three nonnegative eigenvalues.
We can therefore increase their sum to $z$ and then transfer mass
from smaller to larger entries until we reach $(h,z-h,0)$. Thus
\begin{equation}
 7\sphavg{(v^{\rm t}(\mathsf C+t\mathsf C_e)v)^3}
 \le 7\sphavg{(h v_1^2+(z-h)v_2^2)^3}
 =z^3-\tfrac{12}5h(z-h)z .
\end{equation}
For $\lambda\le2/3$, taking $t=0$, $z=1$, $h=2/3$ gives $7/15$.
If $\lambda=1$, then $u$ is parallel to $e$ almost everywhere
and $\mathsf G_v e=0$.

For $2/3<\lambda<1$ the trace bound is $z=1+t(1-\lambda)$.
Since $\mathsf C_e\le\mathsf C-\lambda^2ee^{\rm t}$, the norm is
at most $\max\{\lambda z,(1+t)(1-\lambda)\}$. As long as the first
entry dominates, taking $h=\lambda z$ leaves just the factor
$z^3/(1+t)$ to minimize in the first term of \eqref{angular}.
Differentiation gives
\begin{equation}
 t=\frac{3\lambda-2}{2(1-\lambda)},\qquad z=\frac32\lambda,\qquad
 (1+t)(1-\lambda)=\lambda/2<\lambda z .
\end{equation}
When the subtraction in \eqref{angular} is small, we need a better
norm bound. In $\R e\oplus e^\perp$ the two diagonal blocks are
bounded by $\lambda+t e^{\rm t}\mathsf C_e e$ and $\lambda/2$.
Positivity of $\mathsf C-\lambda^2ee^{\rm t}-\mathsf C_e$ bounds
the squared norm of the off-diagonal block of $\mathsf C+t\mathsf C_e$ by
$t^2(\lambda(1-\lambda)-e^{\rm t}\mathsf C_e e)(1-\lambda)$.
The larger eigenvalue of a symmetric two by two matrix exceeds the
larger diagonal entry by at most the square of the off-diagonal entry
divided by the diagonal gap. Since the gap between our bounds is at
least $\lambda/2$, writing $e^{\rm t}\mathsf C_e e=\lambda(1-\lambda)\tau$
with $0\le\tau\le1$ gives the norm bound
\begin{equation}
 h=\lambda+t\lambda(1-\lambda)\tau+2t^2(1-\lambda)^2(1-\tau)
   =\lambda z-(3\lambda-2)(1-\lambda)(1-\tau).
\end{equation}
This increases with $\tau$. At zero $h-z/2=(18\lambda^2-23\lambda+8)/4>0$,
and at one $h=\lambda z$, so $z/2\le h\le z$.

\smallskip\noindent\emph{The narrow interval near the maximum.}
The resulting upper bound in \eqref{angular} is
\begin{equation}
 \mathfrak p(\lambda,\tau)=\frac{2(1-\lambda)}{\lambda}
       \left(z^3-\tfrac{12}5 h(z-h)z\right)
       -\tfrac85\lambda^3(1-\lambda)^2 \tau^2 .
\end{equation}
It has degree at most five in $\lambda$ and two in $\tau$. To see
where precision matters, set $\tau=1$. Then
\begin{equation}
 \mathfrak p(\lambda,1)
 =\frac{\lambda^2(1-\lambda)}{20}
                \big(135-356\lambda(1-\lambda)\big).
\end{equation}
Its derivative is $-\lambda/20$ times the cubic
$1780\lambda^3-2848\lambda^2+1473\lambda-270$, which increases
on $[2/3,1]$ and changes sign between $0.80855$ and $0.80856$.
The maximum is about $0.49997016$. This explains the choice of
the middle interval in Table~\ref{bern}.

The polynomials $\binom{\nu}{j}u^j(1-u)^{\nu-j}$, $0\le j\le\nu$, form
the Bernstein basis of the polynomials of degree at most $\nu$.
On $[0,1]$ they are nonnegative and sum to one, so the largest coefficient
is an upper bound. In degree two in $\tau$ the coefficients are
\begin{equation}
 \mathfrak p_0=\mathfrak p(\lambda,0),\qquad
 \mathfrak p_2=\mathfrak p(\lambda,1),\qquad
 \mathfrak p_1=2\mathfrak p(\lambda,1/2)-(\mathfrak p_0+\mathfrak p_2)/2 .
\end{equation}
On each interval $[\lambda_-,\lambda_+]$ in Table~\ref{bern}, the $j$th
Bernstein coefficient of degree five follows by expanding $\mathfrak p_i$
about $\lambda_-$,
\begin{equation}
 c^{[\lambda_-,\lambda_+]}_{i,j}
 =\sum_{k=0}^j\frac{\binom{j}{k}}{\binom5k}
   \frac{\mathfrak p_i^{(k)}(\lambda_-)}{k!}(\lambda_+-\lambda_-)^k .
\end{equation}

\begin{table}[!htb]
\centering\small
\caption{Upper bounds on the six Bernstein coefficients of each polynomial.}\label{bern}
\(\displaystyle
\begin{array}{c|ccc}
 {[\lambda_-,\lambda_+]}&\mathfrak p_0&\mathfrak p_1&\mathfrak p_2\\ \hline
 {[2/3,4/5]}&0.468&0.496&0.499457\\
 {[4/5,81/100]}&0.459&0.491&0.499998\\
 {[81/100,1]}&0.456&0.489&0.499955
\end{array}
\)
\end{table}

The largest coefficient is $0.4999971888$, for $i=2$, $j=4$ on
the middle interval. Thus \eqref{n:sob} proves \eqref{div} with
$0.499998$ in place of $1/2$. In particular the factor $2^{-1/6}$
in \eqref{sobA} is not sharp.
\end{proof}

\endgroup

\section{Choice of parameters}\label{params}
The numerical search aimed to minimize the estimated loss in
\eqref{balance} divided by $d^2$, since this ratio determines the
field energy required in the original units. For example, increasing
$\eta$ helps at low momenta but increases $c_J$ in \eqref{single}.
With $c_J$ limited to $0.11465$, the choice $\eta=0.815$ permits
only a narrow range of $d$. The field energy at $\alpha=1/135$
must cover $11.60$, while $b=0.2316d$ must respect the limit on $c_J$.
Thus
\begin{equation}\label{dchoice}
 1.4695<\sqrt{\frac{8\pi\cdot11.60}{135}}\le d\le
 \frac{\sqrt{2\cdot0.11465(1-\eta^2)}}{0.2316\eta}<1.4701 .
\end{equation}
Once the scale is fixed, the main freedom is in distributing
the weights between the two signs and the two angular subspaces.
The eigenvalue estimates in Table~\ref{indices} determine whether
the resulting weights are small enough. The proof uses only the
inequalities for the selected values and requires no optimality.

\begin{table}[!htb]
\centering\small
\caption{Parameters of the estimates in Sections~\ref{scale}--\ref{remaining}.}\label{par1}
\renewcommand{\arraystretch}{1.035}
\begin{tabular}{@{}p{.31\linewidth}p{.655\linewidth}@{}}
\hline
Choice & Role and constraint\\ \hline
$d=1.47$, $b=0.2316d$ &
The field energy must cover the loss $11.60$ in \eqref{balance},
while $b$ limits the perturbation in \eqref{pert}.\\
$\chi=7m/2$ after dilation &
Ensures $m\le2/7<b$ and leaves $\chi/7$ of the weight $V_{\rm cross}$ for
the mass in \eqref{deficit}.\\
$\eta=0.815$, $c_J<0.11465$ &
A larger $\eta$ lowers the low momentum loss but increases
$\eta^2b^2/(2(1-\eta^2))$, which must stay below $0.11465$.\\
$r=1.14$ &
Balances the two radius-dependent terms in \eqref{low}.
For the refinement in \eqref{n:refinement} use $1.056$.\\
$a=23/32$, $0.24$ &
The powers in \eqref{powers} must be positive. The shift
$0.24$ keeps $|D_A|+0.24$ away from zero and $|p|-0.24$ positive on $\Ran Q$.\\
$0.14$, $0.125$ &
Young parameters for the upper bounds on $|p|$ and $|D_A|$,
respectively. Each trades a slope for an additive constant.\\
$0.3853$ &
Exceeds $b^2\sqrt{0.86}/0.28$ in \eqref{major} and permits the
mass estimate \eqref{massshare}.\\
$\tau_0=0.140$, $\tau_1=0.130$ &
Multiply the two weighted norms in \eqref{maincurrent} and
\eqref{comm}. Their reciprocals enter $V_{\rm cross}$ and the commutator cost.\\
$0.56,\ 0.4$ &
Two uses of \eqref{simple}, for the inverse in \eqref{phi}
and for the factor $1/2$ in \eqref{hs}.\\
$0.127,\ 0.140$ &
The two upper bounds for higher angular momenta must satisfy
the Schur estimates \eqref{n:schur} while keeping $V_{\rem}<q_*$.\\
$\lambda_a=0.65,\ 0.92$ &
Larger values decrease $Y_a$ and increase the common weight in
\eqref{sign2}. The order in both rows is $a=23/32,1$.\\
$\upsilon_1=0.88$, $\upsilon_2=0.59$ &
Rounded least-squares coefficients in Section~\ref{cut}.
They affect both \eqref{hh} and the moment $\mathfrak m$.\\
$g_{\crit}=0.033$, $g_{\rem}=0.160$ &
Adding $g_{\iota}\rho$ to $V_{\iota}$ decreases the constant in
Lemma~\ref{hilbert}. Both must exceed $0.016$ for \eqref{spare}.\\
\hline
\end{tabular}
\end{table}

\begin{table}[!htb]
\centering\small
\caption{Parameters of the radial calculation in Section~\ref{count}.}\label{par2}
\renewcommand{\arraystretch}{1.035}
\begin{tabular}{@{}p{.31\linewidth}p{.655\linewidth}@{}}
\hline
Choice & Role and constraint\\ \hline
$c_0=0.703$, $c_1=0.633$ &
Slope and intercept below the tangent sum at $z=0.3$.
We need $c_0>\sup V_{\crit}$ and a sufficiently large coefficient
$c_1$ of the derivative.\\
$\nu,\theta$ in Table~\ref{indices} &
The shift $\nu$ sets the level being counted. The tangent parameter
$\theta$ controls the coupling to $\mathfrak m$ and drops out for $\nu=0$.\\
$\delta_s=1/1600$ &
The Poincar\'e estimate requires $\vmat_{11}\delta_s^2<9$.
The subdivision must also resolve the signs in \eqref{n:count}.\\
$s=12$, $0.00476$ &
Beyond 12 the exponential bound in \eqref{n:tail} makes the
cost at the last boundary value smaller than $0.00476$.\\
\hline
\end{tabular}
\end{table}

\newpage
\section{Verification of the numerical inequalities}\label{arithmetic}
The following checks specify all the finite calculations in the proof.
Decimals in inequalities stand for rational numbers. The comparisons
on intervals are uniform, including their endpoints whenever the
quantities have continuous extensions.

\subsection*{The scale and the low momentum estimate}
With the choices in Table~\ref{par1}, $\kk<0.9061$ and
$2\cdot1.456/(32\pi)<0.029$ give
\begin{equation}\label{n:low}
\begin{aligned}
 0.11464&<\frac{\eta^2b^2}{2(1-\eta^2)}<0.11465,\\
 \frac{64\kk\cdot1.14^2}{45\pi}+
 0.058\eta\left(d^2+\frac{16\pi\kk^4}{3\cdot1.14\,\eta^4}\right)&<1.697 .
\end{aligned}
\end{equation}
For the Sobolev estimate, on the three intervals of Table~\ref{bern}
substitute $\lambda=\lambda_-+(\lambda_+-\lambda_-)u$ with the indicated endpoints $\lambda_-,\lambda_+$.
Expand each polynomial $\mathfrak p_i$ in the degree-five Bernstein
basis. The maxima of the six coefficients are bounded by the
corresponding entries in Table~\ref{bern}. In particular,
\begin{equation}\label{n:sob}
 \max_{[\lambda_-,\lambda_+],\,i,\,j} c^{[\lambda_-,\lambda_+]}_{i,j}<0.499998<\tfrac12,
 \qquad \tfrac12\left(\frac{2}{3\pi^2}\right)^3<0.2316^6 .
\end{equation}
Here $c^{[\lambda_-,\lambda_+]}_{i,j}$ denotes the coefficient with index $j$ of
$\mathfrak p_i$. The largest upper bound occurs on $[0.8,0.81]$.
The formula in Appendix~\ref{sobsec} or evaluation at the six
points $u=j/5$ followed by solution of the linear system gives
the same coefficients. The comparison of $d$ with the
endpoints in \eqref{dchoice} follows by squaring, using the bounds
on $\pi$ below.

\subsection*{Cross term and commutators}
For $C_a$ we sum the first 25 terms of the series and bound the
tail by its first term divided by $1-\sin^2(7\pi/32)$. The last
inequality is checked on each of the 3000 equal intervals
$[t_-,t_+]$ of $[0,1]$.
\begin{equation}\label{n:principal}
\begin{aligned}
 &\frac{b^2\sqrt{0.86}}{0.28}<0.3853,\quad
 \frac4{49}<\frac67\,\frac{2\cdot0.3853\,b^2}{\sqrt{0.86}},
 \quad C_a^2<0.32075,\\
 &\frac{0.32075\,b^2(1.125)^{7/32}}{\tau_0\sqrt{0.86}}<0.29384,\qquad
 4b^2+\frac{0.58}{\sqrt{1.125}}<1.0105,\\
 &\frac{b^2\sqrt{0.44}}{0.56}<0.14,\qquad \sqrt{0.44}>0.663,\\
 &\frac{\sqrt{t_+^2+0.3853^2}+0.3853}{(t_-+0.24)^{9/16}}
       <(t_-+0.58)^{7/16}+\frac{0.144}{t_++0.14}.
\end{aligned}
\end{equation}

\smallskip\noindent\emph{Proof of \eqref{phi}.}
For $0\le t\le1$ the last line of \eqref{n:principal} bounds the
numerator and denominator of $\Phi$ separately on each interval.
The necessity of a correction at $t=0.1$ can be seen by raising
to integer powers. We obtain $\sqrt{0.01+0.3853^2}>0.398$,
$0.34^{9/16}<0.5451$ and $0.68^{7/16}<0.8448$, whence
$0.24(\Phi(0.1)-0.68^{7/16})>0.142$.

For $t\ge1$ we multiply \eqref{phi} by $(t+0.24)^{9/16}$.
The weighted geometric mean dominates the weighted harmonic mean,
which by polynomial division gives
\begin{equation}
 (t+0.24)^{9/16}(t+0.58)^{7/16}
 \ge t+0.38875-\frac{63\cdot0.34^2}{256(t+0.43125)} .
\end{equation}
The constant term $0.38875$ exceeds $0.3853$. Since
$\sqrt{t^2+0.3853^2}\le t+0.3853^2/(2t)$, the remaining deficit
is at most $\big(0.3853^2/2+63\cdot0.34^2/256\big)/t$.
The coefficient of $1/t$ is less than $0.144/1.14$, whereas
$0.144(t+0.24)^{9/16}/(t+0.14)\ge0.144/(1.14t)$. This proves
\eqref{phi} on the whole half-line.

The estimates for the commutators in Section~\ref{commsec} use
the following scalar inequalities.
\begin{equation}\label{n:comm}
\begin{aligned}
 &\sqrt{0.6}>0.774,\qquad b^2\sqrt{0.6}/0.4<0.225,\qquad
 0.225/0.774<0.292,\\
 &\tfrac12+4\cdot0.292^2<1,\quad
 \frac{0.45}{0.55}<0.83,\qquad
 \frac{1.548\cdot0.7-0.45}{\sqrt2+1.548\cdot0.7-0.45}>0.30,\\
 &\frac1{2\sqrt{0.774\cdot0.775}}<0.65,\quad
 \frac{4d}{\sqrt{21}\pi}<0.409,\quad
 \frac{4d}{\sqrt{21}\pi}(1/\sqrt2+0.65b)<0.3792 .
\end{aligned}
\end{equation}

\subsection*{Angular and projection estimates}
The bounds in Table~\ref{ker} follow by substitution in the integrals
of Section~\ref{signsec}. For $a=1$ the estimate with $0.140$ in
the higher channels is independent of $\rho$. For $a=23/32$ we
need the first inequality below. The second controls the denominators
in the critical channels for both pairs $(a,h)$,
\begin{equation}\label{n:schur}
\begin{aligned}
 &(0.128\cdot0.9061)^2\left(\frac1{(1-0.24\rho)^{23/16}}
 +\frac1{0.127(1-0.24\rho)^{23/8}(1+\ell(k))^2}\right)\le0.127,\\
 &\lambda_a-\frac{s_a(\rho)}{(1-h\rho)^{2a}}>0.19
 \qquad (0\le\rho\le1).
\end{aligned}
\end{equation}
For the weight in \eqref{bessel} the two quantities in
Lemma~\ref{defect} satisfy
\begin{equation}\label{n:negative}
 \sup_{k\ge1}k^{-9/16}W(k)<0.36,\qquad
 I_*<0.562,\qquad \frac{4d^2}{\pi^2}\,0.562+0.0074<0.500 .
\end{equation}
For \eqref{n:negative} we divide $0\le z=\rho^{1/32}\le1$ into
4000 equal intervals. Summing the upper bounds on the integrand of
\eqref{bessel} times their lengths gives $I_*<0.561532$. The first
inequality of \eqref{n:schur} uses the intervals of \eqref{n:radial}
below. For the second, either subdivision suffices. As $\rho$ increases,
$w(k)=1-\rho^4$ decreases, whereas $\ell(k)=\sqrt{2\rho^4-\rho^8}$
and $(1-h\rho)^{-2a}$ increase. The sums subtracted in $s_a$ and
$s_{1-a}$ also increase, since the derivative of each successive
odd-even pair is nonnegative. Thus \eqref{sd} gives an upper bound
on $Y_a$ by combining an upper bound on the fraction with a lower
bound on $\lambda_a s_{1-a}$.

\subsection*{Localization of the Coulomb potential}
\smallskip\noindent\emph{Moments for input momentum below one.}
For $y<\rho$ remove the common factor $(\kk/\pi)^2 R_0(\rho)^2$
from the two angular sums of Section~\ref{cut}. Let $C_{\iota}(r)$
denote the coefficient of $y^{2r+2}$ in the remaining series.
In the critical channels we square the Legendre series with the
first term removed. For the other channels we subtract the squares
of the full critical series from $8y^2/(1-y^2)^2$. Thus
\begin{align}
 C_{\crit}(r)&=2\sum_{n=1}^2
    \sum_{\substack{u,v\ge1\\u+v=r+1-n}} b_{n+2u}b_{n+2v},\\
 C_{\rem}(r)&=8(r+1)-2\sum_{n=1}^2
    \sum_{\substack{u,v\ge0\\u+v=r+1-n}} b_{n+2u}b_{n+2v}.
\end{align}
Both coefficients vanish at $r=0$. For $r\ge1$ each product in
the second line is at most $4/3$ for $n=1$ and $16/9$ for $n=2$.
There are $r+1$ and $r$ such products, respectively, so
$0\le C_{\iota}(r)\le8(r+1)$ in both rows. Integrating in $y$
from zero to $\rho$ and using $k\,|\dd k|=\rho^{-3}\dd\rho$ gives
\begin{equation}\label{locmoments}
 \|\Pi_{\iota}\mathcal L'\one_{|p|<1}\|_{\HS}^2=
 (\kk/\pi)^2\sum_{r\ge0}\frac{C_{\iota}(r)}{2r+3}
                   \int_0^1 R_0(\rho)^2\rho^{2r}\,\dd\rho .
\end{equation}
To bound the moments by rational numbers, replace the square root
in the denominator of $R_0$ by a lower bound. Concavity in $\rho^4$ gives
$\sqrt{2-\rho^4}\ge(7-2\rho^4)/5$. With
$z=\tfrac25\rho^2(1-\rho^2)$ the resulting denominator is
$(1+\rho^2)(1+z)$. Hence
\begin{equation}
 R_0(\rho)^2\le\frac{(1-\rho^2)^2}{(1+z)^2}
 \le(1-\rho^2)^2(1-2z+3z^2),
\end{equation}
since $(1+z)^2(1-2z+3z^2)=1+4z^3+3z^4$.
For $r\le64$ evaluate the three terms using
\begin{equation}
 \int_0^1 \rho^{2r+2i}(1-\rho^2)^{2+i}\,\dd\rho
 =\frac{2^{2+i}(2+i)!}{\prod_{u=0}^{2+i}(2r+2i+1+2u)}
 \qquad(i=0,1,2).
\end{equation}
For $r>64$, $R_0(\rho)\le1-\rho^2$ gives a moment at most $r^{-3}$
by the case $i=0$. As $8(r+1)/(2r+3)<4$, the tail in each row is
bounded by $4(\kk/\pi)^2\int_{64}^{\infty} t^{-3}\,\dd t
=2(\kk/\pi)^2/64^2$.

\smallskip\noindent\emph{The two ranges of input momentum.}

The entries of Table~\ref{tableHS}, in the same order, satisfy
\begin{equation}\label{n:hs}
 \left(\|\Pi_{\iota}\mathcal L'\one_{|p|\in I}\|_{\HS}^2\right)_
 {\iota=\crit,\rem\,;\ I=(0,1),(1,\infty)}
 \ \le\ 10^{-6}
 \begin{pmatrix}586&5366\\19712&16504\end{pmatrix}
 \quad\text{entry by entry}.
\end{equation}
For the first column we use the first 65 moments and the remainder
estimate above. For the second we divide both variables in
\eqref{hh} into 640 equal intervals. The first of the quotients
\begin{equation}
 \frac{\ell(k)}{\ell(q)}
       =y^2\sqrt{\frac{2-(ty)^4}{2-t^4}},\qquad
 \frac{w(q)}{w(k)}=\frac{1-t^4}{1-(ty)^4}
\end{equation}
increases in both variables. The second decreases in $t$ and
increases in $y$, so we obtain its upper bound at the lower endpoint
of $t$ and upper endpoint of $y$, and its lower bound at the opposite
corner. This avoids the undefined value at $(1,1)$. We intersect
the bounds on $R(t,y)$ with $[0,1]$ and use that $R_0$ decreases.
The remainder after eight subtracted terms of \eqref{telescoping}
has modulus at most $b_{n+16}y^{18}$ by telescoping. For the
difference in \eqref{hh} we take the larger absolute endpoint before
squaring.

\subsection*{Height, tangent and tail of the radial potential}
We divide $0\le s\le12$ into intervals of length $\delta_s$
and add the interval $0\le\rho\le e^{-12}$. On each interval
we bound the positive factors in \eqref{radialweights} separately,
using the monotonicity described after \eqref{n:negative}.
Since $q_*$ has positive coefficients, we can evaluate it at
the lower endpoint in $\rho$. This gives
\begin{equation}\label{n:radial}
 \max_{0\le\rho\le1} V_{\crit}(\rho)<0.613,\quad
 \min_{0\le\rho\le1}(q_*(\rho)-V_{\rem}(\rho))>0.001,\quad
 V_{\crit}(\rho)=O(\rho^{7/16}) .
\end{equation}
The last statement follows directly from \eqref{radialweights}.
The slope and intercept of the first twenty tangents to the
summands in \eqref{affinetan} at $z=0.3$ satisfy
\begin{equation}\label{n:tangent}
 \sum_{r=1}^{20}d_r\frac{(1+z)(2r^2+z-1)}{(r^2+z)^2}>0.703,\qquad
 \sum_{r=1}^{20}d_r\frac{(1+z)\big((1-z)r^2+2z\big)}{(r^2+z)^2}>0.633 .
\end{equation}
To estimate the tail we divide the first row of \eqref{radialweights}
by $\rho^{7/16}$ before bounding the result on the interval
containing zero. We add $0.2\rho^{9/16}$ and multiply the upper
bound for the sum by $e^{-7\cdot12/16}$ to measure the decay
from $s=12$. Integration
of $e^{-7t/16}(1/0.00476+t)$ gives the second line below.
\begin{equation}\label{n:tail}
\begin{aligned}
 &\sup_{s\ge12} e^{7(s-12)/16}
       \big(V_{\crit}(e^{-s})+0.2e^{-s}\big)<0.0013,\quad
 \frac{2\kk}{3\pi}+\frac{3e^{-12}}{1-e^{-48}}<0.2,\\
 &\frac{0.0013c_0}{c_1(c_0-0.0013)}
 \left(\frac{16}{7\cdot0.00476}+\frac{16^2}{7^2}\right)<1,
 \qquad 0.2e^{-12}/c_1<0.000002 .
\end{aligned}
\end{equation}

\subsection*{Counting and adding the losses}
The subtraction in \eqref{interp} increases the constant matrix
in \eqref{intpot} to
\begin{equation}
 \vhat=\vmat+\frac{1}{9/\delta_s^2-\vmat_{11}}
 \begin{pmatrix}\vmat_{11}\\\vmat_{12}\end{pmatrix}
 \begin{pmatrix}\vmat_{11}&\vmat_{12}\end{pmatrix}.
\end{equation}
The two linear functions with endpoint values $(1,0)$ and $(0,1)$
have integral $\delta_s/2$, while their squares integrate to
$\delta_s/3$ and their product to $\delta_s/6$. Adding the preceding
boundary form gives the following symmetric matrix in the left
value, right value and moment $\mathfrak m$, in that order. We list
its upper triangle.
\begin{equation}\label{cell}
 \bnext=\begin{pmatrix}
 \bmat_{11}+\delta_s^{-1}-\delta_s\vhat_{11}/3&
 -\delta_s^{-1}-\delta_s\vhat_{11}/6&
 \bmat_{12}-\delta_s\vhat_{12}/2\\
 *&\delta_s^{-1}-\delta_s\vhat_{11}/3&-\delta_s\vhat_{12}/2\\
 *&*&\bmat_{22}-\delta_s\vhat_{22}
 \end{pmatrix}.
\end{equation}
Starting with \eqref{bstart}, we complete the square in the first
variable at each step. The new boundary form has entries
\begin{equation}\label{update}
 \bmat_{ij}\ \longleftarrow\
 \bnext_{i+1,j+1}-\frac{\bnext_{1,i+1}\bnext_{1,j+1}}{\bnext_{11}},
 \qquad 1\le i\le j\le2 .
\end{equation}
We number the three shifts in Table~\ref{indices} in increasing
order, $r=1,2,3$ for each $n$. With the lower bounds on the
coefficients specified below, the first two inequalities in
\eqref{n:count} hold on every interval. The terms involving
$\bmat$ refer to the final matrix after the two deductions for the
infinite interval. We obtain
\begin{equation}\label{n:count}
\begin{aligned}
 &\vmat_{11}\delta_s^2<9,\qquad |\bnext_{11}|>1,\qquad
 \min\big\{|\bmat_{11}|,|\bmat_{22}-\bmat_{12}^2/\bmat_{11}|\big\}>0.0004,\\
 &\#\{\bnext_{11}<0\}+\one_{\{\bmat_{11}<0\}}+
       \one_{\{\bmat_{22}-\bmat_{12}^2/\bmat_{11}<0\}}\ \le\ 3-r .
\end{aligned}
\end{equation}
The first count is over all intervals for the given shift.
Thus the bounds are $2,1,0$ in both channels.

The numerical comparison in \eqref{balance} is
\begin{equation}\label{n:balance}
 7.878+1.697+\frac{0.3792^2}{\tau_1}+0.500+
 \frac{0.00596}{g_{\crit}}+\frac{0.03622}{g_{\rem}}
 <11.588079<11.60<11.607<135d^2/(8\pi).
\end{equation}
For the ordinary Sobolev inequality the field-independent parameters
remain fixed as explained in Section~\ref{ordinary}. With $d_{\rm S}=1.3099$,
\begin{equation}\label{n:ordinary}
\begin{aligned}
 &d_{\rm S}\sqrt{2/(3\pi^2)}< b<1.31\sqrt{2/(3\pi^2)},\\
 &7.878+1.697-0.058\eta(d^2-d_{\rm S}^2)+
 \frac{d_{\rm S}^2}{d^2}\left(\frac{0.3792^2}{\tau_1}+0.500\right)
 +\frac{0.00596}{g_{\crit}}+\frac{0.03622}{g_{\rem}}
 <11.237<\frac{165d_{\rm S}^2}{8\pi}.
\end{aligned}
\end{equation}
For the refinement using Read and Schulz~\cite{RS}, our formula \eqref{low} with $r=1.056$ and
$0.046$ in place of $0.058$ gives a loss below $1.448$. Thus
\begin{equation}\label{n:refinement}
 7.878+1.448+\frac{0.3792^2}{\tau_1}+0.500+
 \frac{0.00596}{g_{\crit}}+\frac{0.03622}{g_{\rem}}
 <11.34<11.349<\frac{132d^2}{8\pi}.
\end{equation}
Finally for $(1/\alpha,\vartheta)=(135,0.9995),(137,0.99)$ the
checks for Corollary~\ref{hydrogen} and Proposition~\ref{strengthened} are
\begin{equation}\label{n:sums}
\begin{aligned}
 &\vartheta-8\pi\alpha \cdot5.3682>10^{-4},\qquad
    137/(8\pi)-5.3682>0.082,\\
 &7.878+1.697+\frac{0.3792^2}{\tau_1}+0.500+
 \frac{0.00596}{0.017}+\frac{0.03622}{0.144}<11.79 .
\end{aligned}
\end{equation}

\subsection*{Reproducing the bounds}
The ancillary files on the arXiv abstract page of this article
include the program \texttt{verify-critical.py} and instructions for
running it in \texttt{README-critical.txt}. The program uses only the
standard library of Python 3.8 or later. Its output for the two
subdivisions is given in \texttt{verify-standard.txt} and
\texttt{verify-fine.txt}. The first subdivision suffices.
Halving the interval lengths for the projection
integral and the radial count gives $I_*<0.559636$ and the same
six bounds in \eqref{n:count}. The proof relies on inequalities
over whole intervals in each calculation.

The inequalities $3.1415926<\pi<3.1415927$ follow from the
alternating series in Machin's formula. The trigonometric bounds
in \eqref{n:principal} and \eqref{n:schur} follow from the alternating
Taylor series at the upper endpoint of the argument. For square
roots enclose the exact value between consecutive multiples of
$10^{-18}$ using the integer square root after scaling. Repeated
square roots suffice for the fractional powers. In the angular
calculation of \eqref{n:hs} the unit is $10^{-12}$. For the eight
terms of \eqref{telescoping} start with the highest power of $y^2$.
Two units per step cover the errors in the coefficient and in the
multiplication, since $0\le y^2\le1$.

For \eqref{n:radial} the variable is $z=e^{-s/32}$. Enclose
$e^{-\delta_s/32}$ by the Taylor polynomials of degrees nine and
eight. Multiply successively, decreasing lower endpoints and
increasing upper endpoints to adjacent multiples of $10^{-18}$.
For $\rho\in[\rho_-,\rho_+]$ and $w(k)\in[w_-,w_+]$
the first entry of \eqref{intpot}, before allowing for the uncertainty
in the mixed term, satisfies
\begin{equation}
 \vmat_{11}\le
 \frac{c_0(V_*-\nu\rho_-/w_+^2)}
      {c_1(c_0-V_*+\nu\rho_-/w_+^2)} .
\end{equation}
This follows by monotonicity in $V_*-\nu\rho/w(k)^2$.
For $\nu>0$ bound $d_0$ directly by the endpoints of $w(k)^2$
and $\rho$. For $\nu=0$ cancel $w(k)^2$ before division.
Bound $\vmat_{22}$ from above and $\vmat_{12}$ on both sides,
as in Section~\ref{count}.

For \eqref{n:count} the initial diagonal coefficients are decreased
to multiples of $10^{-18}$. After each completion of a square,
decrease each of the three coefficients of the remaining form to
the next lower multiple of $10^{-18}$, allowing equality, and
subtract one further unit from each diagonal coefficient. This
decreases the form. The change in the off-diagonal coefficient
has modulus at most one unit and is compensated by the two
diagonal decreases by $2|uv|\le |u|^2+|v|^2$. Previously separated
squares are left unchanged. The two final scalar deductions for
$s\ge12$ are the ones stated in Section~\ref{count}.


\begin{thebibliography}{99}
\raggedright
\bibitem{BR} G. E. Brown and D. G. Ravenhall,
On the interaction of two electrons, Proc. Roy. Soc. London Ser. A
208 (1951), 552--559.
\bibitem{BSS} R. Brummelhuis, H. Siedentop and E. Stockmeyer,
The ground state energy of relativistic one-electron atoms
according to Jansen and He{\ss}, Doc. Math. 7 (2002), 167--182.
\bibitem{EPS} W. D. Evans, P. Perry and H. Siedentop,
The spectrum of relativistic one-electron atoms according to
Bethe and Salpeter, Comm. Math. Phys. 178 (1996), 733--746.
\bibitem{FHJN} R. L. Frank, D. Hundertmark, M. Jex and P. T. Nam,
The Lieb--Thirring inequality revisited,
J. Eur. Math. Soc. 23 (2021), 2583--2600.
\bibitem{FSW} R. L. Frank, H. Siedentop and S. Warzel,
The energy of heavy atoms according to Brown and Ravenhall:
the Scott correction, Doc. Math. 14 (2009), 463--516.
\bibitem{HLW} D. Hundertmark, A. Laptev and T. Weidl,
New bounds on the Lieb--Thirring constants,
Invent. Math. 140 (2000), 693--704.
\bibitem{KMS} M. K\"onenberg, O. Matte and E. Stockmeyer,
Existence of ground states of hydrogen-like atoms in relativistic
quantum electrodynamics. II. The no-pair operator,
J. Math. Phys. 52 (2011), 123501.
\bibitem{Kosaki} H. Kosaki, Arithmetic-geometric mean and related
inequalities for operators, J. Funct. Anal. 156 (1998), 429--451.
\bibitem{LW} A. Laptev and T. Weidl,
Sharp Lieb--Thirring inequalities in high dimensions,
Acta Math. 184 (2000), 87--111.
\bibitem{Lieb} E. H. Lieb, Sharp constants in the Hardy--Littlewood--Sobolev
and related inequalities, Ann. of Math. 118 (1983), 349--374.
\bibitem{LSS} E. H. Lieb, H. Siedentop and J. P. Solovej,
Stability and instability of relativistic electrons in classical
electromagnetic fields, J. Stat. Phys. 89 (1997), 37--59.
\bibitem{LTkin} E. H. Lieb and W. Thirring,
Inequalities for the moments of the eigenvalues of the Schr\"odinger
Hamiltonian and their relation to Sobolev inequalities,
in \emph{Studies in Mathematical Physics}, Princeton University Press,
Princeton, NJ, 1976, 269--304.
\bibitem{MS} O. Matte and E. Stockmeyer,
On the eigenfunctions of no-pair operators in classical magnetic fields,
Integral Equations Operator Theory 65 (2009), 255--283.
\bibitem{RS} L. Read and M. R. Schulz,
The sharp one-dimensional Lieb--Thirring inequality for the sum of
eigenvalues, arXiv:2609.10478v2 (2026).
\end{thebibliography}
\end{document}